\documentclass[11pt]{article}
\usepackage[margin=2.5cm]{geometry}
\usepackage{amsmath,amssymb,amsthm,mathtools}
\usepackage{graphicx}
\usepackage{flafter}
\usepackage{booktabs}
\usepackage{placeins}
\usepackage{array}
\usepackage[font=small]{caption}
\usepackage{xcolor}
\usepackage[colorlinks=true,linkcolor=blue!50!black,citecolor=blue!50!black,urlcolor=blue!50!black]{hyperref}
\usepackage[expansion=false]{microtype}
\usepackage{url}
\graphicspath{{fig/}}
\numberwithin{equation}{section}
\newtheorem{theorem}{Theorem}[section]
\newtheorem{proposition}[theorem]{Proposition}

\theoremstyle{remark}

\newcommand{\dd}{\mathrm{d}}
\newcommand{\zd}{\dot z}
\newcommand{\bL}{\mathbf L}
\newcommand{\bX}{\mathbf X}
\newcommand{\bU}{\mathbf U}
\newcommand{\bn}{\mathbf n}
\newcommand{\btau}{\boldsymbol\tau}

\newcommand{\sech}{\operatorname{sech}}
\newcommand{\csch}{\operatorname{csch}}
\newcommand{\arsinh}{\operatorname{arsinh}}
\newcommand{\cof}{\operatorname{cof}}
\newcommand{\tr}{\operatorname{tr}}
\newcommand{\panel}[2]{\begin{minipage}[b]{#1}\centering #2\end{minipage}}

\title{Infinitesimal isometries of surfaces and wave propagation\\ in space--time materials}
\author{Ornella Mattei\\[2pt]
{\small Department of Mathematics, San Francisco State University, San Francisco, CA 94132, USA}}
\date{}

\begin{document}
\maketitle

\begin{abstract}
	\noindent
	The infinitesimal isometries of a surface $z = f(x, t)$ are the small deformations that preserve 
	the length of every curve drawn on it. The vertical component of  such an isometry obeys the Darboux equation. Here we show that, for a special class of surfaces with negative Gaussian curvature,  the Darboux equation is exactly the wave equation of a one-dimensional space--time material with stiffness $f_{tt}$, density $-f_{xx}$ and a coupling of Willis type, $-f_{xt}$, between stress and momentum.  We use such a correspondence to show that classical surfaces give exactly solvable space--time materials, and that known space--time materials explain how surfaces bend. For example, a horn surface gives a material graded in space and in time in which a pulse travelling in one direction never generates a pulse travelling in the other. Furthermore, Scherk's minimal surface gives a P\"oschl--Teller barrier in space and in time, with explicit reflection, transmission, forward and backward coefficients. Conversely, a temporal laminate becomes a saddle that admits bendings and membrane forces growing exponentially away from an actuated edge. Space--time checkerboards become translation surfaces that admit bendings growing exponentially away from an actuated edge, or do not, depending on whether a band gap in one direction meets a pass band in the other direction.
\end{abstract}


\medskip
\noindent\textbf{Highlights}
\begin{itemize}\setlength\itemsep{0pt}
\item Bendings of some surfaces with negative curvature are waves in space--time materials
\item A translated horn surface gives a graded material that does not convert waves
\item Scherk's surface gives a P\"oschl--Teller barrier identical in space and time
\item Temporal laminates give layered saddles that amplify bendings away from an edge
\item Checkerboards give surfaces that amplify bendings only if a pass band meets a gap
\end{itemize}
\section{Introduction}

A surface in three-dimensional space can be bent without being stretched: a sheet of paper can be rolled into a cylinder, and a saddle-shaped shell can be flexed while every curve drawn on it keeps its length. Such deformations are \emph{isometries}, and Gauss proved that they preserve the Gaussian curvature $K$ \cite{Gauss1828,doCarmo1976}. Their linearization, the \emph{infinitesimal isometries}, were studied by Darboux \cite{Darboux1896}: if the middle surface is the graph $z=f(x,t)$ and the deformed surface is $\bX+\epsilon\,\bU$, with $\bX=(x,t,z)$, $\bU=(U_1,U_2,\zd)$, and $\epsilon$ a small parameter, the vertical component $\zd$ of an infinitesimal isometry satisfies 
\begin{equation}\label{eq:darboux0}
	f_{tt}\,\zd_{xx}-2f_{xt}\,\zd_{xt}+f_{xx}\,\zd_{tt}=0.
\end{equation}
The discriminant of the latter, $\Delta=f_{xt}^2-f_{tt}f_{xx}$, is related to the Gaussian curvature by
\begin{equation}\label{eq:K}
	K=-\frac{\Delta}{(1+f_x^2+f_t^2)^2},
	\end{equation}
so that equation \eqref{eq:darboux0} is elliptic when $K>0$, parabolic when $K=0$, and hyperbolic when $K<0$. Equation \eqref{eq:darboux0} underlies the rigidity theory of surfaces \cite{Efimov1948,HanHong2006} and the theory of thin elastic shells, where the infinitesimal isometries are the low-energy, inextensional deformations of the middle surface \cite{Flugge1973,SanchezPalencia1993,Yao2020}. It has recently been solved in closed form for surfaces of translation and origami tessellations \cite{Reddy2026}, and its counting of independent bendings has been tied to topology \cite{Nassar2026}. Note that, by the static--geometric analogy of shell theory, the  operator in \eqref{eq:darboux0} governs the membrane forces, through the stress function of Pucher \cite{Pucher1934,Flugge1973}. Indeed, in the absence of normal load, the self-equilibrated membrane stress states of the shell solve the same hyperbolic equation, so that, on a surface with $K<0$, forces applied along an edge are carried into the shell along the asymptotic curves just as imposed edge motions are. That a motion imposed along an edge of such a shell does not decay into the shell, as it would on a dome, but travels along the asymptotic curves of the surface is well known \cite{SanchezPalencia1993}. How the shape of the shell controls this transport, and in particular whether the shell can amplify the motion rather than merely carry it, is much less clear, because the Darboux equation has variable coefficients and can be solved in closed form only for special surfaces.

A parallel question has been asked about waves in space--time materials, whose properties vary both in space and in time. These materials were first studied in electrical engineering \cite{Cullen1958,Morgenthaler1958,CassedyOliner1963,Cassedy1967,Fante1971}, and Lurie and coworkers later gave them a mathematical theory under the name of dynamic materials \cite{LurieBook2017,LurieWeekes2006,Lurie2009,Lurie2017}. In mechanics they have been realized as modulated phononic crystals and metamaterials, in which a travelling modulation makes propagation non-reciprocal and produces an effective coupling of Willis type between stress and momentum \cite{Trainiti2016,NassarChen2017,NassarXu2017,Wang2018,Nassar2020}. Modulating in time also brings effects with no counterpart in static media: topological effects \cite{Chen2019,Caballero2025}, and time interfaces that split a wave into a forward and a backward wave, as now observed in phononic lattices \cite{Kim2024} and in elastic beams \cite{Wang2025}. In optics, where the same phenomena are reviewed in \cite{Caloz2020,Galiffi2022,Yin2022,Engheta2023,Asgari2024,Yu2026}, the backward wave generated at a time interface and diffraction in time have also been observed \cite{Moussa2023,Tirole2023}. Of these effects, the one that matters most for the question about shells is amplification: combined with a spatial microstructure, a time modulation can amplify waves or keep them bounded, as in space--time checkerboards and field-pattern geometries \cite{MiltonMattei2017,MatteiMilton2017,MatteiMilton2017EPL,Sharabi2022,MatteiGulizzi2023}, and in impedance-matched media the energy accumulates along limit cycles of the characteristics \cite{LurieWeekes2006,DaviesHiltunen2026}. Whether a given modulation amplifies waves is decided by Floquet theory and band diagrams, which are well developed. What is rare, on the other hand, is a modulation in which waves can be written in closed form.

The two subjects therefore have complementary strengths. The theory of space--time materials has tools that tell when waves grow, which shell theory has not used. The theory of surfaces has a stock of classical surfaces whose bendings can be found explicitly \cite{Darboux1896,Reddy2026}, and the theory of space--time materials has few exactly solvable modulations. This suggests two questions, one for each subject, each of which the other may answer. \emph{Can the tools that predict amplification in space--time materials tell how the shape of a shell controls, and possibly amplifies, a motion imposed along its edge?} And, \emph{can classical surfaces provide space--time materials in which waves can be computed exactly?} Both questions require a dictionary between the two problems. We obtain it by showing that \eqref{eq:darboux0} is exactly the wave equation of a one-dimensional space--time material.

In a one-dimensional space--time material, the field $u(x,t)$ satisfies
\begin{equation}\label{eq:wave0}
\frac{\partial}{\partial x}\Big(\alpha\,\frac{\partial u}{\partial x}\Big)=\frac{\partial}{\partial t}\Big(\beta\,\frac{\partial u}{\partial t}\Big),
\end{equation}
where the stiffness $\alpha(x,t)>0$ and the density $\beta(x,t)>0$ depend on position and time.

To establish the correspondence between \eqref{eq:darboux0} and \eqref{eq:wave0}, consider a surface of translation, for which $f(x,t)=a(x)+b(t)$. Then,  the mixed derivative $f_{xt}$ in \eqref{eq:darboux0}  vanishes and the Darboux equation reads $b''(t)\,\zd_{xx}+a''(x)\,\zd_{tt}=0$. Now, if the stiffness depends only on time, $\alpha(x,t)=\alpha(t)$, and the density only on space,  $\beta(x,t)=\beta(x)$, then \eqref{eq:wave0} reads $\alpha(t)\,u_{xx}-\beta(x)\,u_{tt}=0$. Hence, the two equations coincide when
\begin{equation}\label{eq:dict_intro}
\alpha(t)=b''(t)>0,\qquad \beta(x)=-a''(x)>0.
\end{equation}
In other words, the bending of a translation surface is a wave in a material whose stiffness is modulated in time and whose density is modulated in space. For a general surface, the term $-2f_{xt}\zd_{xt}$ in \eqref{eq:darboux0} has no counterpart in \eqref{eq:wave0}. It does have one, though, in the generalization
\begin{equation}\label{eq:willis0}
\frac{\partial}{\partial x}\Big(\alpha\,\frac{\partial u}{\partial x}+w\,\frac{\partial u}{\partial t}\Big)=\frac{\partial}{\partial t}\Big(\beta\,\frac{\partial u}{\partial t}-w\,\frac{\partial u}{\partial x}\Big),
\end{equation}
in which the stress and the momentum are coupled through a third coefficient $w(x,t)$, a scalar coupling of the type introduced by Willis \cite{Willis1981,MiltonWillis2007}. Theorem~\ref{thm:main} shows that \eqref{eq:darboux0} and \eqref{eq:willis0} are the same equation, term by term, when
\begin{equation}\label{eq:dictionary0}
\alpha=f_{tt},\qquad \beta=-f_{xx},\qquad w=-f_{xt}.
\end{equation}
Specifically, a material described by the properties $(\alpha,\beta,w)$ comes from a surface if and only if $\alpha_x+w_t=0$ and $\beta_t-w_x=0$, that is, if and only if the first order terms of its wave equation vanish. 

The correspondence \eqref{eq:dictionary0} works in both directions, and what is defined for one problem acquires a meaning in the other. The characteristic curves of the material are the asymptotic curves of the surface. Interfaces between materials are curves along which the curvature of the surface jumps while its tangent plane stays continuous, and the interface conditions of the material are those of the surface. Wave speeds, impedances and the subsonic or supersonic character of a modulation, in turn, become properties of the shape. With this dictionary we can answer the two questions. Read as surfaces, known space--time materials tell which shells amplify an edge motion. A temporal laminate, for instance, gives a saddle layered along $t$ that admits bendings, and membrane forces in the associated load problem, growing exponentially away from an actuated edge. A translation surface with layered or rippled Hessian profiles admits exponentially growing bendings if and only if a pass band of its profile in one direction meets a band gap of its profile in the other. Read as materials, classical surfaces give modulations in which waves can be computed exactly. A horn surface gives a material graded in space and in time whose general solution is explicit and which does not convert waves between the two characteristic branches, and a result of Bluman \cite{Bluman1983} identifies all translation surfaces with this property. Scherk's minimal surface gives a P\"oschl--Teller barrier that is the same in space and in time: we give its scattering coefficients explicitly, and we show that a pulse meeting both barriers leaves with its forward part unchanged and with a backward part generated only by its odd part.

The paper is organized as follows. Section~\ref{sec:background} sets up infinitesimal isometries and space--time materials. Section~\ref{sec:correspondence} establishes the correspondence and characterizes the materials that come from surfaces. Section~\ref{sec:surf2mat} reads three kinds of surfaces as materials, each with a classical example (the saddle, the horn and Scherk's surface), and Section~\ref{sec:mat2surf} reads three families of known space--time materials as surfaces. There, with the saddle layered along $t$, we also discuss what the growth means for a shell. Section~\ref{sec:conclusions} discusses the results and their limits, and Appendix~\ref{app:numerics} describes the numerical methods.

\section{Setting}\label{sec:background}

\subsection{Infinitesimal isometries}\label{sec:isometries}

Let $\bX=(x,\,t,\,f(x,t))$ be a point of the surface and $\bX_\epsilon=\bX+\epsilon\,\bU$ a point of the deformed surface, with
\[
\bU=\frac{\dd\bX_\epsilon}{\dd\epsilon}\Big|_{\epsilon=0}=(U_1,\,U_2,\,\zd).
\]
The dot denotes the variation with respect to $\epsilon$, not a derivative with respect to $t$. The field $\bU$ is an infinitesimal isometry if $\dd\bX\cdot\dd\bU=0$ for every direction $(\dd x,\dd t)$. Then
\begin{equation}\label{eq:lengths}
|\dd\bX+\epsilon\,\dd\bU|^2=|\dd\bX|^2+\epsilon^2|\dd\bU|^2,
\end{equation}
so that lengths change only at second order in $\epsilon$. Since $\bX=(x,t,f)$, the coefficients of $\dd x^2$, $\dd t^2$ and $\dd x\,\dd t$ in $\dd\bX\cdot\dd\bU$ must vanish:
\begin{equation}\label{eq:i-iii}
\text{(i)}\ U_{1,x}+f_x\,\zd_x=0,\qquad \text{(ii)}\ U_{2,t}+f_t\,\zd_t=0,\qquad \text{(iii)}\ U_{1,t}+U_{2,x}+f_x\,\zd_t+f_t\,\zd_x=0.
\end{equation}
Equations (i)--(iii) prescribe the infinitesimal strain of $(U_1,U_2)$, viewed as a displacement of the plane. Taking $\partial_t^2$ of (i), plus $\partial_x^2$ of (ii), minus $\partial_x\partial_t$ of (iii), which is the compatibility condition of Saint-Venant for this strain, eliminates $U_1$ and $U_2$ and gives
\begin{equation}\label{eq:compat_sv}
\partial_t^2\big(f_x\,\zd_x\big)+\partial_x^2\big(f_t\,\zd_t\big)-\partial_x\partial_t\big(f_x\,\zd_t+f_t\,\zd_x\big)=-\big(f_{tt}\,\zd_{xx}-2f_{xt}\,\zd_{xt}+f_{xx}\,\zd_{tt}\big)=0,
\end{equation}
since the terms with first or third derivatives of $\zd$ cancel. Hence the vertical component of an infinitesimal isometry solves the Darboux equation \eqref{eq:darboux0}. Conversely, on a simply connected domain the compatibility condition is also sufficient, so that for every solution $\zd$ of \eqref{eq:darboux0} equations (i)--(iii) have a solution $(U_1,U_2)$, unique up to an infinitesimal rigid motion of the plane, $(U_1+d_1+\omega t,\,U_2+d_2-\omega x)$. We therefore work with $\zd$.

\subsection{Space--time materials}\label{sec:materials}

In a homogeneous material, data travel along the characteristic lines $x\pm ct=\text{const}$ with the speed $c=\sqrt{\alpha/\beta}$, as given by d'Alembert's formula \cite{dAlembert1747,Strauss2008}. In a space--time material the speed $c=\sqrt{\alpha/\beta}$ and the impedance $\gamma=\sqrt{\alpha\beta}$ depend on $x$ and $t$. With the coupling $w$, the wave equation \eqref{eq:willis0} reads
\begin{equation}\label{eq:wave_matrix_form}
\nabla\cdot(\bL\nabla u)=0,\qquad \nabla=(\partial_x,\partial_t),\qquad \bL=\begin{pmatrix}\alpha&w\\ w&-\beta\end{pmatrix}.
\end{equation}
If the material parameters present jumps across curves in the space--time plane, the latter is understood in the weak sense,
\begin{equation}\label{eq:weak}
\iint\nabla\varphi\cdot\bL\,\nabla u\;\dd x\,\dd t=0\quad\text{for all }\varphi\in C^\infty_c,
\end{equation}
which imposes the continuity of $u$ and of the flux $\bn\cdot\bL\nabla u$ across an interface with normal $\bn$ (Section~\ref{sec:dictionary}). Therefore, across a spatial interface $x=\text{const}$, the stress $\sigma=\alpha u_x+w u_t$ is continuous, whereas across a temporal interface $t=\text{const}$, it is the momentum $p=\beta u_t -wu_x$ that is continuous. When $w=0$, a pulse is partly reflected at a spatial interface, and at a temporal interface it splits into a forward and a backward pulse \cite{Morgenthaler1958,Fante1971,Caloz2020}. Expanding the derivatives in \eqref{eq:wave_matrix_form} gives
\begin{equation}\label{eq:willis_expanded}
\alpha\,u_{xx}+2w\,u_{xt}-\beta\,u_{tt}+\big(\alpha_x+w_t\big)u_x+\big(w_x-\beta_t\big)u_t=0 .
\end{equation}
The characteristic speeds are determined by the principal part of \eqref{eq:willis_expanded}: a curve with $\dd x/\dd t=c$ is a characteristic when $\alpha-2wc-\beta c^2=0$. The two characteristic speeds are
\begin{equation}\label{eq:speeds}
c_\pm=\frac{-w\pm\sqrt{\alpha\beta+w^2}}{\beta}.
\end{equation}
Equation~\eqref{eq:wave_matrix_form} is hyperbolic exactly when $\alpha\beta+w^2>0$, a quantity that reduces to the square of the impedance $\gamma$ when $w=0$. For $w\neq0$, the speeds $|c_+|$ and $|c_-|$ differ, so that pulses travel at different speeds in the two directions, as in modulated media \cite{NassarXu2017}.

\section{Infinitesimal isometries are waves}\label{sec:correspondence}

\subsection{The correspondence}\label{sec:thm}

\begin{theorem}[Correspondence]\label{thm:main}
	Let $f$ be three times continuously differentiable on a simply connected domain $D$. A twice continuously differentiable function $\zd$ on $D$ is the vertical component of an infinitesimal isometry of the graph of $f$ over $D$ if and only if it solves the wave equation \eqref{eq:willis0} with the coefficients \eqref{eq:dictionary0}.
\end{theorem}

\begin{proof}
By Section~\ref{sec:isometries}, $\zd$ is the vertical component of an infinitesimal isometry if and only if it solves the Darboux equation \eqref{eq:darboux0}. Simple connectedness is used there to reconstruct the horizontal components $U_1$ and $U_2$. With the coefficients \eqref{eq:dictionary0}, the left-hand side of \eqref{eq:willis0} minus its right-hand side is
\begin{equation}\label{eq:main}
	\partial_x\big(f_{tt}\,\zd_x-f_{xt}\,\zd_t\big)-\partial_t\big(f_{xt}\,\zd_x-f_{xx}\,\zd_t\big)=f_{tt}\,\zd_{xx}-2f_{xt}\,\zd_{xt}+f_{xx}\,\zd_{tt},
\end{equation}
because the first order terms, $(f_{ttx}-f_{xtt})\,\zd_x+(f_{xxt}-f_{xtx})\,\zd_t$, vanish. The right-hand side is the Darboux operator.
\end{proof}

In other words, the matrix $\bL$ of the material in \eqref{eq:wave_matrix_form} is the cofactor of the Hessian of $f$,
\begin{equation}\label{eq:cof}
	\bL=\begin{pmatrix}f_{tt}&-f_{xt}\\-f_{xt}&f_{xx}\end{pmatrix}=\cof\big(\nabla\nabla f\big),
\end{equation}
whose rows are divergence free: in the notation of \eqref{eq:willis_expanded}, the wave equation of a surface has no first order terms,
\begin{equation}\label{eq:cancel}
	\alpha_x+w_t=0,\qquad \beta_t-w_x=0 .
\end{equation}
We write $u$ or $\zd$ for the same function, $u$ when we read it as a wave and $\zd$ when we read it as a bending.

\subsection{Which surfaces give space--time materials}\label{sec:dictionary}

\paragraph{Positivity and curvature.} The coefficients \eqref{eq:dictionary0} are the properties of a material only if the stiffness and the density are positive, that is, only if
\begin{equation}\label{eq:positive}
	f_{tt}>0>f_{xx}:
\end{equation}
the surface curves upward along the $t$-direction and downward along the $x$-direction. \emph{These are the surfaces that give space--time materials, and the only ones we consider.} By \eqref{eq:K} and \eqref{eq:dictionary0},
\begin{equation}\label{eq:K_gamma}
	K=-\frac{\alpha\beta+w^2}{\big(1+|\nabla f|^2\big)^2},
\end{equation}
so $K<0$ exactly where the wave equation is hyperbolic. Condition~\eqref{eq:positive} implies $K<0$, but not conversely. Since $\alpha$, $\beta$ and $w$ are entries of the Hessian in the chosen axes, and not curvatures, which also involve the slope $\nabla f$, positivity is a property of the surface together with its axes. For a translation surface $f=a(x)+b(t)$ we therefore call $b''(t)$ and $-a''(x)$ its \emph{Hessian profiles}.

\paragraph{Characteristics.} The characteristic directions $(\dd x,\dd t)$ of \eqref{eq:darboux0} satisfy $f_{xx}\,\dd x^2+2f_{xt}\,\dd x\,\dd t+f_{tt}\,\dd t^2=0$. The left-hand side is the second fundamental form multiplied by $\sqrt{1+|\nabla f|^2}$, so \emph{the characteristic curves of the material are the asymptotic curves of the surface}. They separate the directions along which the surface curves upward from those along which it curves downward, as a light cone separates time-like from space-like directions. The $t$-direction is time-like, and the edge $t=0$ is space-like, so that data given on it define a well-posed Cauchy problem.

\paragraph{Curvature jumps.} Smoothness is used only to write the right-hand side of \eqref{eq:main}. Many of our surfaces are made of smooth pieces glued with continuous tangent planes, so that the Hessian, and with it the material, is bounded but jumps across curves. The correspondence then holds in the weak form \eqref{eq:weak}, which with \eqref{eq:cof} reads
\begin{equation}\label{eq:main_weak}
	\iint\nabla\varphi\cdot\cof(\nabla\nabla f)\,\nabla\zd\;\dd x\,\dd t=0\qquad\text{for all smooth }\varphi\text{ with compact support},
\end{equation}
and \eqref{eq:cancel} holds in the sense of distributions. The curvature jumps are the interfaces of the material. Since the tangent plane is continuous, the Hessian can jump across a curve with unit normal $\bn$ and unit tangent $\btau$ only by a rank-one matrix (Hadamard's compatibility condition), and by \eqref{eq:cof} so can $\bL$:
\begin{equation}\label{eq:rank1}
[\nabla\nabla f]=a\,\bn\otimes\bn,\qquad [\bL]=a\,\btau\otimes\btau,
\end{equation}
for a scalar function $a$ on the curve, where $[\cdot]$ denotes the jump across the curve. Across a line $t=\text{const}$ only $\alpha$ may jump, and across a line $x=\text{const}$ only $\beta$. The weak form \eqref{eq:main_weak} gives the continuity of $\zd$ and of its flux $\bn\cdot\bL\nabla\zd$ across the jump.

\subsection{Which space--time materials give surfaces}\label{sec:which}

The condition \eqref{eq:cancel} is also sufficient.

\begin{proposition}[Materials that come from surfaces]\label{prop:compat}
Let $\alpha$, $\beta$ and $w$ be continuously differentiable on a simply connected domain. There is a surface $z=f(x,t)$ that gives this material through \eqref{eq:dictionary0} if and only if \eqref{eq:cancel} holds. Then $f$ is unique up to an affine function. The same holds when $\alpha$, $\beta$ and $w$ are bounded and jump across curves, with \eqref{eq:cancel} understood in the sense of distributions. The surface then has a continuous tangent plane and a bounded Hessian.
\end{proposition}

\begin{proof}
Necessity is \eqref{eq:cancel}. For sufficiency, the first equation in \eqref{eq:cancel} says that $(-w,\alpha)$ is curl free, so there is $g$ with $g_x=-w$, $g_t=\alpha$. The second says that $(-\beta,-w)$ is curl free, so there is $h$ with $h_x=-\beta$, $h_t=-w$. Since $h_t=g_x$, also $(h,g)$ is curl free, and there is $f$ with $f_x=h$, $f_t=g$, so that $f_{tt}=\alpha$, $f_{xx}=-\beta$ and $f_{xt}=-w$. On a simply connected domain a curl-free field is a gradient, also in the sense of distributions, and each potential is unique up to a constant.
\end{proof}

Adding an affine function to $f$ shears space, $z\mapsto z+a_0+a_1x+a_2t$. This changes the metric and the curvatures but not the Hessian, hence not the bendings, in agreement with the theorem of Darboux and Sauer that infinitesimal flexibility is invariant under projective maps \cite{Izmestiev2009}. The proposition concerns the identification \eqref{eq:dictionary0} in the fixed axes $x$ and $t$. Materials that take this form only after a change of coordinates are not classified here.

\paragraph{Materials without coupling.} If $w=0$, then \eqref{eq:cancel} gives $\alpha=\alpha(t)$ and $\beta=\beta(x)$, and the surface is the translation surface
\begin{equation}\label{eq:ab}
	f(x,t)=a(x)+b(t),\qquad a(x)=-\int_0^x(x-s)\,\beta(s)\,\dd s,\qquad b(t)=\int_0^t(t-s)\,\alpha(s)\,\dd s,
\end{equation}
normalized by $f=0$ and $\nabla f=0$ at the origin.

\section{From surfaces to space--time materials}\label{sec:surf2mat}

In this section we read three kinds of hyperbolic surfaces as materials. In each subsection we first describe the surface and its bendings, found by solving the Darboux equation \eqref{eq:darboux0} with Cauchy data at $t=t_0$, and then the corresponding material and its waves. Note that the Cauchy data at $t=t_0$ have a mechanical meaning. An infinitesimal isometry is, at each point, an infinitesimal rotation: there is a field $\boldsymbol\omega$ with $\dd\bU=\boldsymbol\omega\times\dd\bX$. If the edge $t=t_0$ of a shell is moved by a support that prescribes $\bU$ along it, then $\bU_x=\boldsymbol\omega\times\bX_x$ is known along the edge, and (i) in \eqref{eq:i-iii} says that the support does not stretch the edge. This determines $\boldsymbol\omega$ up to its component along $\bX_x$, which is the rotation of the shell about its edge and is left free. A support that also prescribes this rotation, as a clamped, moving edge does, determines $\bU_t=\boldsymbol\omega\times\bX_t$, and hence $\zd_t$, along the edge: it fixes exactly the data $\zd$ and $\zd_t$ at $t=t_0$. Each wave problem below is then the response of the ideal membrane to an edge actuation.

\subsection{A saddle corresponds to a homogeneous material}\label{sec:saddle}

\subsubsection{The surface} 
\begin{figure}[ht]
\centering
\panel{0.45\textwidth}{\includegraphics{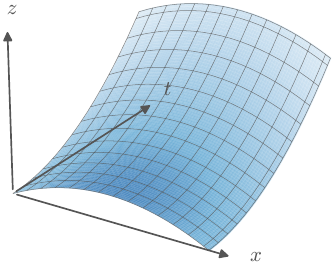}\\ (a)}\hfill
\panel{0.45\textwidth}{\includegraphics{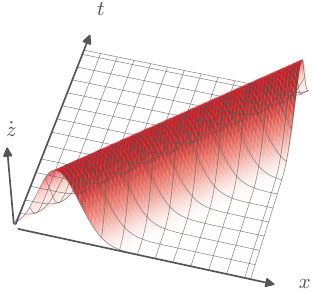}\\ (b)}
\caption{The saddle. (a) The surface $z=At^2-Bx^2$ with $A=B=\frac12$, shaded by its Gaussian curvature. (b) The bending $\zd=g(x-t)$, with $g(s)=\exp(-((s+0.6)/0.25)^2)$, which corresponds to a right-going pulse in a homogeneous material.}
\label{fig:saddle}
\end{figure}

The saddle $f(x,t)=At^2-Bx^2$, with $A,B>0$, has $f_{tt}=2A$, $f_{xx}=-2B$, $f_{xt}=0$, and Gaussian curvature $K=-4AB\,(1+4B^2x^2+4A^2t^2)^{-2}$. The corresponding Darboux equation is $A\,\zd_{xx}=B\,\zd_{tt}$, that is, $\zd_{tt}=c^2\zd_{xx}$ with $c=\sqrt{A/B}$. We solve it with the Cauchy data $\zd(x,0)=g(x)$, $\zd_t(x,0)=-c\,g'(x)$, where $g$ is any twice differentiable function of one variable, describing the shape imposed on the edge $t=0$ of the saddle. The solution is the bending $\zd=g(x-ct)$: the shape $g$ is constant along the rulings $x-ct=\text{const}$ of the saddle. Figure~\ref{fig:saddle} shows the case $A=B=\frac12$, with $g$ a Gaussian.

\subsubsection{The material} The saddle corresponds to a material with stiffness $\alpha=f_{tt}=2A$, density $\beta=-f_{xx}=2B$ and coupling $w=-f_{xt}=0$. This is a homogeneous material with speed $c=\sqrt{A/B}$ and impedance $\gamma=2\sqrt{AB}$, whose characteristic lines $x\pm ct=\text{const}$ are the rulings of the saddle. The bending of the surface is the right-going wave given by d'Alembert's formula for the initial conditions $u(x,0)=g(x)$, $u_t(x,0)=-c\,g'(x)$.

\subsection{If its bendings separate, a translation surface corresponds to a graded material that does not convert waves}\label{sec:horn}

\subsubsection{The surfaces} On the saddle, the bending is constant along one family of asymptotic curves, the rulings. We now look for the translation surfaces $f=a(x)+b(t)$ whose bendings separate in the same way, up to a factor, into a part constant along each family of asymptotic curves. For a translation surface the Darboux equation reads $\zd_{tt}=c^2\zd_{xx}$ with $c=\sqrt{\alpha(t)/\beta(x)}$, and Bluman \cite{Bluman1983} determined the speeds $c(x,t)$ for which this equation can be mapped to the wave equation with constant coefficients. The next proposition is his result, stated for surfaces. For completeness we give a short proof, with the converse in the form used here.

\begin{proposition}[Translation surfaces without conversion \cite{Bluman1983}]\label{prop:hornfamily}
	Let $I$ and $J$ be open intervals, and let $f=a(x)+b(t)$ be three times continuously differentiable on the rectangle $I\times J$, with $\beta=-a''>0$ on $I$ and $\alpha=b''>0$ on $J$. Moreover,  let
	\begin{equation}\label{eq:pq}
		m=\beta^{-1/2},\qquad n=\alpha^{-1/2},\qquad \hat x=\int\frac{\dd x}{m(x)},\qquad \hat t=\int\frac{\dd t}{n(t)} .
	\end{equation}
	\begin{itemize}
		\item[(i)] If $m$ and $n$ are polynomials of degree at most two with the same discriminant, the bendings of the surface are exactly the functions
		\begin{equation}\label{eq:hornfamily_sol}
			\zd=\sqrt{m(x)\,n(t)}\,\big[G(\hat t-\hat x)+H(\hat t+\hat x)\big],
		\end{equation}
		with $G$ and $H$ arbitrary.
		\item[(ii)] Conversely, if there is a nonvanishing function $\varphi(x,t)$ such that $\varphi\,\big[G(\hat t-\hat x)+H(\hat t+\hat x)\big]$ is a bending for every $G$ and $H$, then $\varphi$ is a constant multiple of $\sqrt{mn}$, and $m$ and $n$ are polynomials of degree at most two with the same discriminant.
	\end{itemize}
\end{proposition}
\begin{proof}
The Darboux equation is $\alpha\zd_{xx}=\beta\zd_{tt}$, that is, $m^2\zd_{xx}=n^2\zd_{tt}$. Since $m\,\partial_x=\partial_{\hat x}$ and $n\,\partial_t=\partial_{\hat t}$, it reads $\zd_{\hat x\hat x}-m'\zd_{\hat x}=\zd_{\hat t\hat t}-n'\zd_{\hat t}$, where $m'=\dd m/\dd x$ and $n'=\dd n/\dd t$. Let $\zd=\sqrt{mn}\,W$. Since $\partial_{\hat x}\sqrt m=\frac12m'\sqrt m$ and $\partial_{\hat x}m'=mm''$,
\[
\zd_{\hat x\hat x}-m'\zd_{\hat x}=\sqrt{mn}\,\Big[W_{\hat x\hat x}-\frac{\delta_m}{4}\,W\Big],\qquad \delta_m=m'^2-2mm'',
\]
and similarly in $\hat t$, with $\delta_n=n'^2-2nn''$. The Darboux equation becomes
\begin{equation}\label{eq:normalform}
W_{\hat x\hat x}-W_{\hat t\hat t}=\frac{\delta_m-\delta_n}{4}\,W .
\end{equation}
If $m=c_2x^2+c_1x+c_0$, then $\delta_m=c_1^2-4c_0c_2$ is the discriminant of $m$, and the same holds for $n$. If the two discriminants are equal, \eqref{eq:normalform} is the wave equation $W_{\hat x\hat x}=W_{\hat t\hat t}$ on a rectangle of the $(\hat x,\hat t)$ plane, whose solutions are exactly $G(\hat t-\hat x)+H(\hat t+\hat x)$, which gives \eqref{eq:hornfamily_sol} with $\varphi=\sqrt{mn}$.

Conversely, let $\varphi\big[G(\hat t-\hat x)+H(\hat t+\hat x)\big]$ be a bending for every $G$ and $H$, and let $\psi=\varphi/\sqrt{mn}$. In the variables $\mu=\hat t-\hat x$, $\nu=\hat t+\hat x$, \eqref{eq:normalform} reads $4W_{\mu\nu}+\frac14(\delta_m-\delta_n)W=0$. Inserting $W=\psi\,G(\mu)$ gives $G\,\big[4\psi_{\mu\nu}+\frac14(\delta_m-\delta_n)\psi\big]+4\psi_\nu\,G'=0$. With $G=1$ the bracket vanishes, and then with $G=\mu$ we find $\psi_\nu=0$. In the same way $W=\psi\,H(\nu)$ gives $\psi_\mu=0$. Hence $\psi$ is a nonzero constant and $\delta_m=\delta_n$. Since $\delta_m$ depends only on $x$ and $\delta_n$ only on $t$, both are equal to the same constant. Differentiating $m'^2-2mm''=\text{const}$ gives $mm'''=0$, so $m'''=0$ since $m>0$: $m$ is a polynomial of degree at most two, and so is $n$, with the same discriminant.
\end{proof}

The saddles of Section~\ref{sec:saddle} are the case of constant $m$ and $n$, and every surface $f=\kappa_2/(6(t-t_0)^2)-\kappa_1/(6(x-x_0)^2)$ with $\kappa_1,\kappa_2>0$ is a case with $m$ and $n$ quadratic. All these have discriminant zero. With $m=1-\ell^2x^2$ and $n=1-\ell^2t^2$, of discriminant $4\ell^2$, the surface is
\[
f=\frac{t\,\operatorname{artanh}(\ell t)-x\,\operatorname{artanh}(\ell x)}{2\ell},\qquad |\ell x|<1,\ |\ell t|<1,
\]
and with $m=1+\ell^2x^2$ and $n=1+\ell^2t^2$, of discriminant $-4\ell^2$, it is $f=\big(t\arctan(\ell t)-x\arctan(\ell x)\big)/(2\ell)$. Both tend to a saddle as $\ell\to0$, so the family contains deformations of the saddle that keep the property of d'Alembert's solution. The two profiles need not be of the same kind: $m=2\ell x$ and $n=1-\ell^2t^2$ also qualify.

\subsubsection{The horn surface} 
\begin{figure}[ht]
\centering
\panel{0.32\textwidth}{\includegraphics{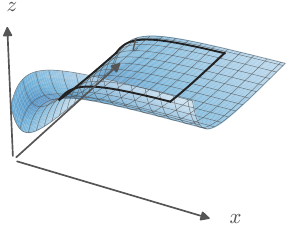}\\ (a)}\hfill
\panel{0.32\textwidth}{\includegraphics{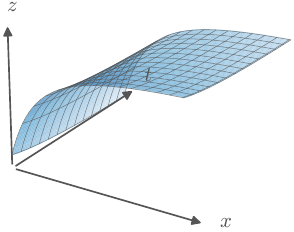}\\ (b)}\hfill
\panel{0.32\textwidth}{\includegraphics{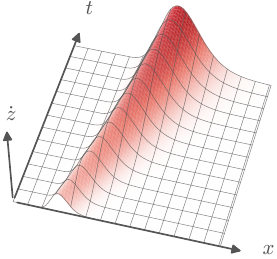}\\ (c)}\\[6pt]
\panel{0.5\textwidth}{\includegraphics{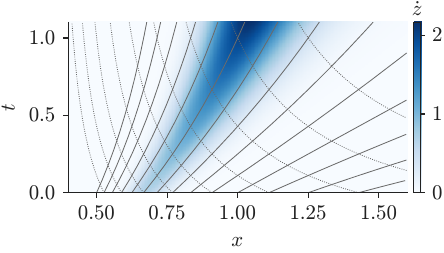}\\ (d)}
\caption{The horn surface. (a) The surface $f=\frac{1}{6t^2}-\frac{1}{6x^2}$ on $0.3\leq x,t\leq2.2$, shaded by its Gaussian curvature. The black outline is the part $0.4\leq x\leq1.6$, $1\leq t\leq2.1$ shown in (b--d). (b) The translated horn \eqref{eq:horn} with $t_*=1$ on the patch $0.4\leq x\leq1.6$, $0\leq t\leq1.1$. (c) The bending \eqref{eq:horn_sol} with $H=0$ and $G(s)=\exp(-((s+0.5)/0.15)^2)$. The patch lies in the region $D$ of \eqref{eq:horn_D}, whose boundary at $t=1.1$ is $x=1.909$. Along the crest the bending grows from $\max\zd=0.668$ at $t=0$ to $2.164$ at $t=1.1$. (d) The same bending, with the right-going (solid) and left-going (dotted) characteristic curves.}
\label{fig:horn}
\end{figure}

We now study in detail the surface $f(x,t)=\frac{1}{6t^2}-\frac{1}{6x^2}$, $x,t>0$, shown in Figure~\ref{fig:horn}(a), which has $f_{tt}=t^{-4}$, $f_{xx}=-x^{-4}$ and $f_{xt}=0$. We call it a horn surface because of its shape: away from the axes it is almost flat, since $f\to0$ as $x$ and $t$ grow, while near the axis $t=0$ it rises without bound and near the axis $x=0$ it falls without bound, flaring like the bell of a horn. The surface is not defined on the edge $t=0$, where the Darboux equation degenerates, so we translate it in $t$ by $t_*>0$:
\begin{equation}\label{eq:horn}
f(x,t)=\frac{1}{6\tau^2}-\frac{1}{6x^2},\qquad \tau=t+t_*,\qquad x>0,\ t\ge0,
\end{equation}
shown in Figure~\ref{fig:horn}(b). Then, $f_x=1/(3x^3)$, $f_t=-1/(3\tau^3)$ and
\begin{equation}\label{eq:horn_K}
K=-\frac{1}{x^4\tau^4\big(1+\frac{1}{9x^6}+\frac{1}{9\tau^6}\big)^2}.
\end{equation}
The Darboux equation is $x^4\zd_{xx}=\tau^4\zd_{tt}$. The translated horn is the case $m=x^2$, $n=\tau^2$ of Proposition~\ref{prop:hornfamily}, for which $\sqrt{mn}=x\tau$, $\hat x=-1/x$ and $\hat t=-1/\tau$. Hence every bending of the horn is
\begin{equation}\label{eq:horn_sol}
\zd(x,t)=x\,\tau\,\Big[G\Big(\frac1\tau-\frac1x\Big)+H\Big(\frac1\tau+\frac1x\Big)\Big],
\end{equation}
with $G$ and $H$ arbitrary. The asymptotic curves of the horn are $1/\tau\mp1/x=\text{const}$, so that, up to the factor $x\tau$, the bending is the sum of a part constant along one family of asymptotic curves and a part constant along the other.

The data on the edge $t=0$ determine the bending only in part of the quadrant. In the variables $\xi=1/x$ and $\zeta=1/\tau$, the problem is the wave equation $W_{\xi\xi}=W_{\zeta\zeta}$ for $W=\zd/(x\tau)$, with data on $\zeta=1/t_*$, and, since $t$ increases as $\zeta$ decreases, the solution is continued towards smaller $\zeta$. The edge $t=0$, $x>0$, on which the data are given, becomes the half line $\zeta=1/t_*$, $\xi>0$. These data therefore determine the bending exactly in 
\begin{equation}\label{eq:horn_D}
D=\Big\{\xi>\frac1{t_*}-\zeta\Big\}=\Big\{(x,t):\ x<\frac{t_*(t+t_*)}{t}\Big\},
\end{equation}
and outside $D$ a condition at $x=\infty$ ($\xi=0$) is needed: the asymptotic curves $s=1/\tau-1/x$ with $s>0$ reach $x=\infty$ at the finite value $\tau=1/s$. In $D$, the bending with $H=0$ in \eqref{eq:horn_sol} is the unique one with data
\begin{equation}\label{eq:horn_data}
\zd(x,0)=x\,t_*\,G(s_*),\qquad \zd_t(x,0)=x\,G(s_*)-\frac{x}{t_*}\,G'(s_*),\qquad s_*=\frac1{t_*}-\frac1x,
\end{equation}
which follow from $\partial_t[x\tau G(s)]=xG(s)+x\tau G'(s)\,\partial_ts$ and $\partial_ts=-1/\tau^2$. The function $G$ is the profile along the asymptotic variable $s$, not the shape imposed on the edge. The patch of Figure~\ref{fig:horn}(b--d) lies in $D$, so that no condition is needed on its sides, and along its crest the bending grows away from the edge through the factor $x\tau$ in \eqref{eq:horn_sol}.

\subsubsection{The material} The horn corresponds to a material with
\begin{equation}\label{eq:horn_mat}
\alpha=\frac{1}{\tau^4},\qquad \beta=\frac{1}{x^4},\qquad w=0,\qquad c=\frac{x^2}{\tau^2},\qquad \gamma=\frac{1}{x^2\tau^2},
\end{equation}
graded both in space and in time. Its characteristic curves are the asymptotic curves $1/\tau\mp1/x=\text{const}$. Along a curve $1/\tau-1/x=\text{const}$, $x$ increases with $t$, so the first term of \eqref{eq:horn_sol} is a right-going wave and the second a left-going one. Since \eqref{eq:horn_sol} is the general solution, \emph{there is no conversion between the two characteristic branches in this material}: a pulse that starts on one branch stays on it, although both the speed and the impedance change in space and in time. Note that a string of constant stiffness whose density varies as $x^{-4}$ is one of the classical exactly solvable inhomogeneous strings \cite{Rayleigh1877,Borg1946,Amore2010}, and, as its solution shows, it does not convert waves either. By Proposition~\ref{prop:hornfamily}, the same holds for the temporal part alone, a homogeneous material whose stiffness varies in time as $\tau^{-4}$, and for the combination of the two. As an equation, $\zd_{tt}=(x^2/\tau^2)^2\,\zd_{xx}$ belongs to the family of wave equations studied by Bluman \cite{Bluman1983}. When $m$ and $n$ are not of this form, the right-hand side of \eqref{eq:normalform} does not vanish and the bendings no longer separate. For translation surfaces whose two Hessian profiles coincide, we now show that the material then converts waves.

\subsection{If its two Hessian profiles coincide, a translation surface corresponds to a material graded in the same way in space and in time}\label{sec:scherk}

\subsubsection{The surfaces}\label{sec:symm} Consider the translation surfaces $f(x,t)=h(t)-h(x)$ with $h''>0$, whose two Hessian profiles are the same function $\rho=h''$. The symmetry $x\leftrightarrow t$ maps such a surface onto itself up to $z\mapsto-z$. The corresponding material has stiffness $\alpha=\rho(t)$ and density $\beta=\rho(x)$: it is graded in time exactly as it is graded in space. With $m=\rho(x)^{-1/2}$ and $n=\rho(t)^{-1/2}$ in \eqref{eq:pq}, that is, with the variables $\hat x=\int\sqrt{\rho(x)}\,\dd x$ and $\hat t=\int\sqrt{\rho(t)}\,\dd t$, the computation of \eqref{eq:normalform} in the proof of Proposition~\ref{prop:hornfamily} gives, with $\zd=(\rho(x)\rho(t))^{-1/4}W$,
\begin{equation}\label{eq:gen_barrier}
W_{\hat x\hat x}-q(\hat x)\,W=W_{\hat t\hat t}-q(\hat t)\,W,\qquad q=\frac{\rho''}{4\rho^2}-\frac{5\rho'^2}{16\rho^3},
\end{equation}
with the same function $q$ in space and in time. Here primes denote derivatives of $\rho$ with respect to its argument, $x$ or $t$, and $q(\hat x)$ is $q$ evaluated at the point $x$ corresponding to $\hat x$. If $q$ is constant, the two terms $qW$ cancel, and \eqref{eq:gen_barrier} is the wave equation of a homogeneous material with unit speed, whose solutions $G(\hat x-\hat t)+H(\hat x+\hat t)$ keep their shape and do not convert. This is the case of Proposition~\ref{prop:hornfamily} with $m=n$. The whole effect of the grading is therefore in the variation of $q$. Separating variables, $W=P(\hat x)\,Q(\hat t)$, gives
\begin{equation}\label{eq:sep_gen}
-P''+q(\hat x)\,P=k^2P,\qquad -Q''+q(\hat t)\,Q=k^2Q,
\end{equation}
where $k^2$ is the separation constant: the same Schr\"odinger equation, with potential $q$, in space and in time. Where $q$ is constant, $P$ and $Q$ are plane waves, and where $q$ varies, a wave is partly reflected in space, as by a potential, and split into forward and backward waves in time. The material therefore has the same scatterer in space and in time. For Scherk's surface the scatterer is a smooth barrier, and its coefficients are known in closed form, as shown below.

\subsubsection{Scherk's surface} 
\begin{figure}[ht]
\centering
\panel{0.32\textwidth}{\includegraphics{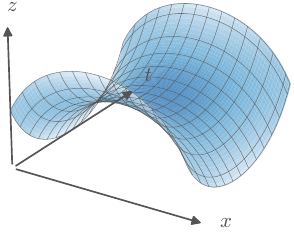}\\ (a)}\hfill
\panel{0.32\textwidth}{\includegraphics{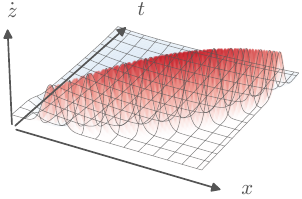}\\ (b)}\hfill
\panel{0.32\textwidth}{\includegraphics{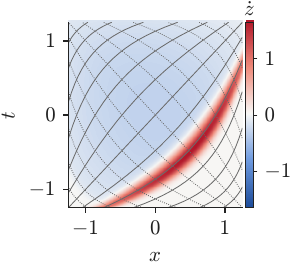}\\ (c)}
\caption{Scherk's surface. (a) The surface \eqref{eq:scherk} on $|x|,|t|\leq1.25$, shaded by its Gaussian curvature. (b) The bending, computed numerically on $|x|<\pi/2$ (Appendix~\ref{app:numerics}), with the data $\zd(x,t_0)=\exp(-((x+0.7)/0.15)^2)$, $\zd_t(x,t_0)=-(\cos x/\cos t_0)\,\zd_x(x,t_0)$ at $t_0=-1.25$. (c) The same bending, with the characteristic curves $\arsinh(\tan x)\mp\arsinh(\tan t)=\text{const}$ of the two families: right-going (solid) and left-going (dotted).}
\label{fig:scherk}
\end{figure}

Scherk's minimal surface \cite{Scherk1835},
\begin{equation}\label{eq:scherk}
f(x,t)=\ln\cos x-\ln\cos t,\qquad |x|<\pi/2,\ |t|<\pi/2,
\end{equation}
shown in Figure~\ref{fig:scherk}(a), with one of its bendings in Figure~\ref{fig:scherk}(b,c), has $f_{xx}=-\sec^2x$, $f_{tt}=\sec^2t$, $f_{xt}=0$ and
\begin{equation}\label{eq:scherk_K}
K=-\frac{\sec^2x\,\sec^2t}{\big(1+\tan^2x+\tan^2t\big)^2}.
\end{equation}
The Darboux equation is $\cos^2x\,\zd_{xx}=\cos^2t\,\zd_{tt}$. Its asymptotic directions, $\dd x/\dd t=\pm\cos x/\cos t$, become vertical, that is, parallel to the sides $x=\pm\pi/2$, as these sides are approached. Scherk's surface is the case $h(r)=-\ln\cos r$ of the surfaces above, with $\rho(x)=\sec^2x$, for which $\hat x$ and $\hat t$ are the Mercator-type variables
\begin{equation}\label{eq:mercator}
\hat x=\arsinh(\tan x),\qquad \hat t=\arsinh(\tan t),
\end{equation}
which map the square onto the plane, and $q(\hat x)=\frac14+\frac14\sech^2\hat x$. The constants cancel in \eqref{eq:gen_barrier}, which becomes, with $\zd=\sqrt{\cos x\,\cos t}\;W$,
\begin{equation}\label{eq:scherk_v}
W_{\hat x\hat x}-W_{\hat t\hat t}=\tfrac14\sech^2\hat x\;W-\tfrac14\sech^2\hat t\;W .
\end{equation}
The right-hand side of \eqref{eq:scherk_v} does not vanish, so the bendings do not separate as in \eqref{eq:hornfamily_sol}, and for general data they have no closed form. Below we solve \eqref{eq:scherk_v} exactly for data of a special form, by separation of variables, and for a pulse that meets both barriers (Theorem~\ref{thm:joint}).

\subsubsection{The material} Scherk's surface corresponds to the following graded material in $x$ and in $t$:
\begin{equation}\label{eq:scherk_mat}
\alpha=\sec^2t,\qquad \beta=\sec^2x,\qquad w=0.
\end{equation}
The material occupies the interval $|x|<\pi/2$ during the time interval $|t|<\pi/2$, and its speed $c=\cos x/\cos t$ vanishes at the ends $x=\pm\pi/2$. A pulse therefore never reaches the ends while the material exists: the characteristic curves, $\dd x/\dd t=\pm c$, are the curves $\arsinh(\tan x)\mp\arsinh(\tan t)=\text{const}$, along which $\tan x$ becomes infinite, that is, $x$ reaches $\pm\pi/2$, only when $\tan t$ does, that is, at the final time $t=\pi/2$.

The variables $(\hat x,\hat t)$ in \eqref{eq:mercator} measure position and time in units in which the speed of the material is one everywhere: since $\dd\hat x=\dd x/\cos x$ and $\dd\hat t=\dd t/\cos t$, along a characteristic curve, where $\dd x/\dd t=\pm\cos x/\cos t$, we have $\dd\hat x/\dd\hat t=\pm1$. In these variables, $q$ varies only through the terms $\frac14\sech^2\hat x$ in space and $\frac14\sech^2\hat t$ in time, which therefore contain the whole effect of the grading. The term $\frac14\sech^2\hat x\;W$ depends only on position. It is concentrated around $\hat x=0$, the middle of the bar, and decays like $e^{-2|\hat x|}$ away from it. It acts as a smooth spatial barrier: a wave that crosses it is partly transmitted and partly reflected, as at a spatial interface. The term $\frac14\sech^2\hat t\;W$ depends only on time. It is concentrated around $\hat t=0$, that is, around $t=0$, and acts as a smooth temporal barrier, switched on and off around that time: as at a temporal interface, it splits a wave into a forward and a backward part, but the change of the material is gradual rather than abrupt. Note that smooth temporal transitions of this kind are of current interest in optics \cite{Galiffi2022taper,Antyufeyeva2025}. \emph{In the variables $(\hat x,\hat t)$, the Scherk material is thus a homogeneous material with a spatial barrier around $\hat x=0$ and a temporal barrier around $\hat t=0$, and the two barriers are the same function}, a consequence of the symmetry $x\leftrightarrow t$ of Scherk's surface.

\subsubsection{Scattering in space and in time} For Scherk's surface, with the constant $\frac14$ of $q$ absorbed into the separation constant, the separated equations \eqref{eq:sep_gen} are
\begin{equation}\label{eq:PQ}
	-P''+\tfrac14\sech^2\hat x\;P=k^2P,\qquad -Q''+\tfrac14\sech^2\hat t\;Q=k^2Q,
\end{equation}
with $k>0$. Far from the barriers, $P$ is a combination of $e^{\pm ik\hat x}$ and $Q$ of $e^{\pm ik\hat t}$, so that $k$ is a wavenumber in the variable $\hat x$, and the product $e^{ik\hat x}e^{-ik\hat t}$ is a wave moving towards increasing $\hat x$. The first equation in \eqref{eq:PQ} is the Schr\"odinger equation of a particle of energy $k^2$ meeting the potential barrier $\frac14\sech^2\hat x$. This is the potential of Epstein and of P\"oschl and Teller \cite{Epstein1930,PoschlTeller1933}, at the strength $\frac14$, for which the reflection and transmission amplitudes are known in closed form. The second equation is the same equation in the variable $\hat t$: writing $\mathcal H y=-y''+\frac14\sech^2(r)\,y$ for functions $y$ of one variable $r$, \eqref{eq:PQ} reads $\mathcal HP=k^2P$ and $\mathcal HQ=k^2Q$, so that \emph{the same operator governs the dependence of the wave on position and on time}. The two equations differ only in how their solutions are selected: in space, by a wave that comes from one side of the barrier, and in time, by a wave that comes from the past. Let $\psi_k$ be the solution of the first equation that describes a wave of unit amplitude incident on the spatial barrier from the left: far to the left it is the sum of the incident wave $e^{ik\hat x}$ and of a reflected wave of amplitude $R(k)$, and far to the right it is a transmitted wave of amplitude $T(k)$,
\begin{equation}\label{eq:psi}
	\psi_k(\hat x)=e^{ik\hat x}+R(k)\,e^{-ik\hat x}\quad(\hat x\to-\infty),\qquad \psi_k(\hat x)=T(k)\,e^{ik\hat x}\quad(\hat x\to+\infty).
\end{equation}
With the time dependence $e^{-ik\hat t}$, the terms $e^{ik\hat x}$ travel to the right and the term $e^{-ik\hat x}$ to the left. The complex numbers $R(k)$ and $T(k)$ are the reflection and transmission coefficients of the spatial barrier. In the same way, let $\chi_k$ be the solution of the second equation that describes a wave incident on the temporal barrier from the past: before the barrier it is $e^{-ik\hat t}$, and after it, it is the sum of a wave with the same time dependence, of amplitude $F(k)$, and of a wave with the opposite one, of amplitude $B(k)$,
\begin{equation}\label{eq:chi}
	\chi_k(\hat t)=e^{-ik\hat t}\quad(\hat t\to-\infty),\qquad \chi_k(\hat t)=F(k)\,e^{-ik\hat t}+B(k)\,e^{ik\hat t}\quad(\hat t\to+\infty).
\end{equation}
The product $e^{ik\hat x}\chi_k(\hat t)$ describes an incoming right-going wave $e^{ik(\hat x-\hat t)}$ that leaves the temporal barrier as a forward wave of amplitude $F$ and a backward wave $e^{ik(\hat x+\hat t)}$ of amplitude $B$: $F(k)$ and $B(k)$ are the forward and backward coefficients of the temporal barrier.
The coefficients of the spatial barrier are classical, and those of the temporal barrier follow from them, because the two barriers are the same function.

\begin{proposition}[Scattering coefficients]\label{prop:PT}
	For $k>0$, the reflection and transmission coefficients of the spatial barrier are \cite{Epstein1930,PoschlTeller1933,LandauLifshitz1977}
	\begin{equation}\label{eq:RT}
		T=\frac{\Gamma(\frac12-ik)^2}{\Gamma(-ik)\,\Gamma(1-ik)},\qquad R=-i\csch(\pi k)\,T,\qquad |T|=\tanh\pi k,\qquad |R|=\sech\pi k,
	\end{equation}
	where $\Gamma$ is Euler's gamma function, and the forward and backward coefficients of the temporal barrier are
	\begin{equation}\label{eq:FB}
		F=\frac1T,\qquad B=\frac RT=-i\csch\pi k,\qquad |F|=\coth\pi k,\qquad |F|^2-|B|^2=1 .
	\end{equation}
\end{proposition}

\begin{proof}
		The spatial coefficients are the classical ones of the barrier $\nu\sech^2\hat x$ \cite[\S25, Problem~4]{LandauLifshitz1977}, evaluated at $\nu=\frac14$ with the reflection formula $\Gamma(z)\Gamma(1-z)=\pi/\sin(\pi z)$ \cite{DLMF}. For the temporal problem, $Q$ satisfies the same equation as $P$, with $\hat t$ in place of $\hat x$. Since $\sech^2$ is even, $\chi(\hat t)=\psi_k(-\hat t)/T$ is also a solution. By \eqref{eq:psi}, as $\hat t\to-\infty$, that is $-\hat t\to+\infty$, it behaves as $T\,e^{-ik\hat t}/T=e^{-ik\hat t}$, and as $\hat t\to+\infty$, that is $-\hat t\to-\infty$, it behaves as $\big(e^{-ik\hat t}+R\,e^{ik\hat t}\big)/T$. Since the potential decays exponentially, a solution is determined by its behaviour as $\hat t\to-\infty$. Hence $\chi=\chi_k$, and comparison with \eqref{eq:chi} gives $F=1/T$ and $B=R/T$. The values of $B$ and $|F|$ in \eqref{eq:FB} follow from \eqref{eq:RT}, and $|F|^2-|B|^2=(1-|R|^2)/|T|^2=1$ since $|R|^2+|T|^2=1$.
\end{proof}

Interpreting the scattering coefficients, we see that for the material corresponding to Scherk's surface, long waves are almost totally reflected by the spatial barrier and strongly amplified by the temporal one, with $|F|\sim|B|\sim1/(\pi k)$ as $k\to0$. On the other hand, short waves cross both barriers almost unchanged, with $|R|\approx|B|\approx2e^{-\pi k}$. The relation $F=1/T$ ties the temporal barrier to the spatial one: it holds because the two barriers are the same function, and it is the key to the next result.

\subsubsection{A pulse meeting both barriers}\label{sec:joint}

We now send a pulse through the two barriers at once (Figure~\ref{fig:joint}). In the variables $(\hat x,\hat t)$ an incoming right-going pulse is $W=\Phi(\hat x-\hat t)$ for $\hat t\to-\infty$. It reaches the spatial barrier $\hat x=0$ at the time $\hat t=0$ of the temporal barrier when $\Phi$ is centred at the origin. We call $\Phi_{\rm o}(z)=\frac12\big(\Phi(z)-\Phi(-z)\big)$ the odd part of $\Phi$, and we write $\mathcal F[\,\cdot\,]$ for the Fourier transform, with the convention $\Phi(z)=\int\mathcal F[\Phi](k)\,e^{ikz}\dd k$.

\begin{theorem}[Joint barrier]\label{thm:joint}
Let a right-going pulse $W=\Phi(\hat x-\hat t)$, with $\Phi$ real and rapidly decreasing, come from the distant past, $\hat t\to-\infty$. Then, after both barriers, as $\hat t\to+\infty$, the solution of \eqref{eq:scherk_v} with this incoming pulse is
\begin{equation}\label{eq:joint}
W(\hat x,\hat t)\approx\Phi(\hat x-\hat t)+G(\hat x+\hat t),\qquad G(s)=-\frac1{2\pi}\int_{-\infty}^{\infty}\Phi(z)\Big[\tanh\frac{z-s}{2}+\tanh\frac{z+s}{2}\Big]\dd z .
\end{equation}
Equivalently, $\mathcal F[G](k)=2\,\mathcal F[\Phi_{\rm o}](k)\,R(k)/T(k)$, with $R/T=-i\csch\pi k$ extended to $k<0$ by the same formula. Hence:
\begin{enumerate}
\item[(i)] The forward pulse leaves the two barriers unchanged.
\item[(ii)] The backward pulse $G$ depends only on the odd part of $\Phi$, and it is an even function.
\item[(iii)] If $\Phi$ is even, no backward pulse is generated.
\end{enumerate}
\end{theorem}

\begin{proof}
Since the barriers have no bound states, the solution is a superposition of the products $\psi_k(\hat x)\chi_k(\hat t)$, and, with $\psi_{-k}=\overline{\psi_k}$ and $\chi_{-k}=\overline{\chi_k}$ so that $W$ is real, the incoming pulse selects
\begin{equation}\label{eq:superposition}
W(\hat x,\hat t)=\int_{-\infty}^{\infty}\mathcal F[\Phi](k)\,\psi_k(\hat x)\,\chi_k(\hat t)\,\dd k .
\end{equation}
\begin{figure}[b]
\centering
\panel{0.32\textwidth}{\includegraphics{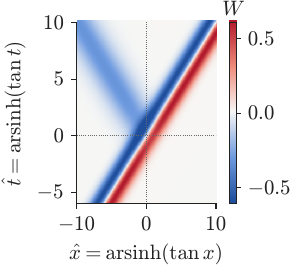}\\ (a)}\hspace{0.08\textwidth}
\panel{0.32\textwidth}{\includegraphics{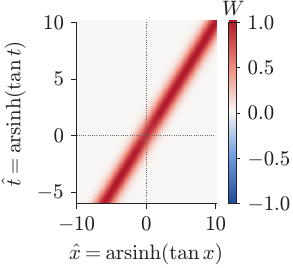}\\ (b)}\\[6pt]
\panel{0.32\textwidth}{\includegraphics{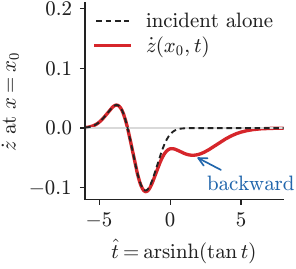}\\ (c)}\hspace{0.08\textwidth}
\panel{0.32\textwidth}{\includegraphics{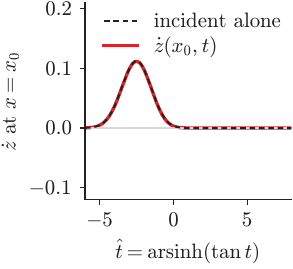}\\ (d)}
\caption{A pulse meeting both barriers of the Scherk material, data at $\hat t_0=-6$. (a,b) The field $W$ in the variables $(\hat x,\hat t)$ for the odd pulse $\Phi(z)=z\,\exp(-z^2/2)$ and the even pulse $\Phi(z)=\exp(-z^2/2)$. The barriers are centred on the dotted lines. Both pulses have unit width and are centred at $\hat x=-6$, clear of both barriers. (c,d) The bending $\zd=\sqrt{\cos x\cos t}\,W$ for the same two pulses at the fixed position $x_0=-\arctan(\sinh3)=-1.471$, that is $\hat x_0=-3$, against $\hat t$, with the incident pulse alone (dashed): the incident pulse passes $x_0$ first, and the bending then returns to zero for the even pulse, while for the odd pulse a backward pulse arrives (arrow).}
\label{fig:joint}
\end{figure}
Indeed, as $\hat t\to-\infty$, $\chi_k\to e^{-ik\hat t}$ by \eqref{eq:chi}. By \eqref{eq:psi}, the incident part $e^{ik\hat x}$ of $\psi_k$ then gives $\Phi(\hat x-\hat t)$, a pulse located at $\hat x=\hat t$, on the left of the barrier, where this part of $\psi_k$ lives. The reflected part $R\,e^{-ik\hat x}$ gives a pulse located at $\hat x=-\hat t$, on the right, and the transmitted part $T\,e^{ik\hat x}$ a pulse located at $\hat x=\hat t$, on the left: neither lies where the corresponding part of $\psi_k$ lives, and both vanish in the limit. Hence $W\to\Phi(\hat x-\hat t)$.

As $\hat t\to+\infty$, $\chi_k\to F\,e^{-ik\hat t}+B\,e^{ik\hat t}$. On the right of the barrier, $\psi_k=T\,e^{ik\hat x}$. Since $TF=1$, the term $TF\,e^{ik(\hat x-\hat t)}$ gives the forward pulse $\Phi(\hat x-\hat t)$, located at $\hat x=\hat t$, while the term $TB\,e^{ik(\hat x+\hat t)}$ would be located at $\hat x=-\hat t$, on the left, and vanishes. On the left, $\psi_k=e^{ik\hat x}+R\,e^{-ik\hat x}$, and the terms located at $\hat x=-\hat t$ are $B\,e^{ik(\hat x+\hat t)}$ and $RF\,e^{-ik(\hat x+\hat t)}$, whose coefficients are both equal to $R/T$. With $s=\hat x+\hat t$, and since $R/T$ is odd in $k$, they give
\[
\begin{aligned}
\int\mathcal F[\Phi](k)\,\frac RT\,\big(e^{iks}+e^{-iks}\big)\,\dd k&=\int\big(\mathcal F[\Phi](k)-\mathcal F[\Phi](-k)\big)\,\frac RT\,e^{iks}\,\dd k\\
&=\int2\,\mathcal F[\Phi_{\rm o}](k)\,\frac RT\,e^{iks}\,\dd k=G(s).
\end{aligned}
\]
The remaining terms on the left, $F\,e^{ik(\hat x-\hat t)}$ and $RB\,e^{-ik(\hat x-\hat t)}$, are located at $\hat x=\hat t$, on the right, and vanish. Some care is needed at low frequency, since $F$, $B$ and $RB$ are of order $1/k$ as $k\to0$, so that the corresponding pulses are not localized one by one. Their singular parts cancel in pairs: $\mathcal F[\Phi_{\rm o}](0)=0$ makes $2\mathcal F[\Phi_{\rm o}]R/T$ bounded, and the same cancellation, with $R(0)=-1$, makes the combined coefficient of the last two terms bounded, so that the argument applies to the two combinations. Finally, $\int e^{-ikz}(-i\csch\pi k)\,\dd k=-\tanh(z/2)$, taken as a principal value at $k=0$, so that $G$ is the convolution of $\Phi_{\rm o}$ with $\frac1\pi\tanh(z/2)$, which gives \eqref{eq:joint}. Since $R/T$ and $\mathcal F[\Phi_{\rm o}]$ are odd, $\mathcal F[G]$ is even, and so is $G$. Finally, $G=0$ when $\Phi$ is even.
\end{proof}

Figure~\ref{fig:joint} illustrates Theorem~\ref{thm:joint}: an odd pulse leaves a backward pulse behind it and an even pulse does not. Since $|B|\sim1/(\pi k)$ at low frequency, long odd pulses generate a backward pulse stronger than themselves. A pulse that is not centred on the diagonal, $\Phi(z)=\Phi_0(z-d)$ with $\Phi_0$ even, has a nonzero odd part, and generates a backward pulse that grows with $|d|$.

Theorem~\ref{thm:joint} extends to the surfaces of Section~\ref{sec:symm}, whose equation \eqref{eq:gen_barrier} has the same function $q$ in space and in time. Suppose that $\hat x$ covers the whole line and that $q$, up to a constant, is a barrier that decays exponentially and has no bound states. Then the proof of Theorem~\ref{thm:joint} applies, with $B=R'/T$, where $R'$ is the reflection coefficient for waves incident from the right. The forward pulse is unchanged, since $F=1/T$. An even pulse generates no backward pulse, since the unitarity relation $\bar TR'+\bar RT=0$ makes its two backward contributions cancel. Only the evenness of $G$ in (ii) uses the evenness of $q$.

\section{From space--time materials to surfaces}\label{sec:mat2surf}

We now start from space--time materials whose wave behaviour is known, build the corresponding surfaces with \eqref{eq:ab} or \eqref{eq:dictionary0}, and read the waves as bendings. In each subsection we first describe the material and its waves, and then the corresponding surface and its bendings.

\subsection{A temporal laminate corresponds to a saddle layered along \texorpdfstring{$t$}{t}}\label{sec:laminate}

\subsubsection{The material} 
\begin{figure}[ht]
\centering
\panel{0.33\textwidth}{\includegraphics{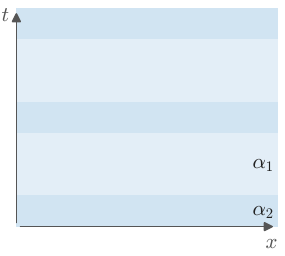}\\ (a)}\hfill
\panel{0.62\textwidth}{\includegraphics{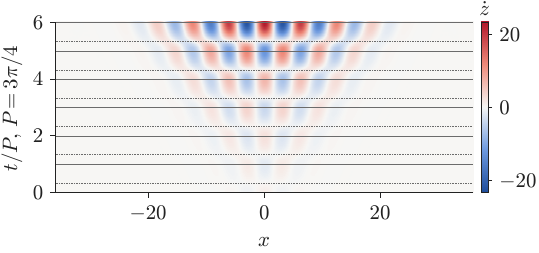}\\ (b)}\\[6pt]
\panel{0.45\textwidth}{\includegraphics{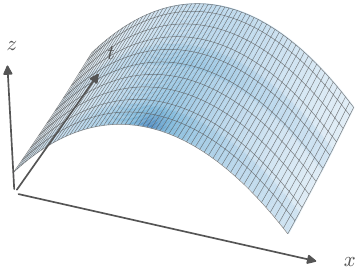}\\ (c)}\hfill
\panel{0.45\textwidth}{\includegraphics{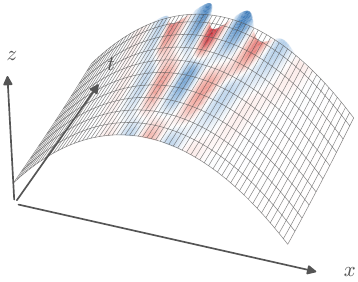}\\ (d)}
\caption{The temporal laminate and the saddle layered along $t$. (a) The material, with $\alpha_2=4$ on layers of duration $\tau_2=\pi/4$ and $\alpha_1=1$ on layers of duration $\tau_1=\pi/2$, starting with a stiff layer. The period is $P=3\pi/4$. (b) The wave, with data $u(x,0)=\cos^4(x/8)\cos x$ for $|x|<4\pi$, $u(x,0)=0$ otherwise, and $u_t(x,0)=0$. The data are concentrated near $k=1$, where both phases in \eqref{eq:trace} equal $\pi/2$, the right-hand side is $-\frac52$ and the multipliers are $-2$ and $-\frac12$, so that the mode $\cos x$ doubles in amplitude at every period. Horizontal lines mark the periods $t=mP$ (solid) and the ends of the stiff layers (dotted). Over the first six periods $\max_x|u|$ grows by the factors $1.59$, $1.46$, $1.66$, $1.79$, $1.83$ and $1.85$, approaching $2$, and reaches $23.3$ at $t=6P$. (c) The surface \eqref{eq:layered} on $|x|\leq20$, $0\leq t\leq2P$, shaded by its Gaussian curvature. (d) The same surface deformed, $\bX+\epsilon\bU$, with $\epsilon=0.025$ ($\max\epsilon|\bU|=0.56$), coloured by $\zd$. The undeformed surface is shown as a mesh.}
\label{fig:laminate}
\end{figure}

Consider a temporal laminate, that is, a material that is homogeneous in space and whose properties change instantaneously in time. Specifically, let the mass density be $\beta=1$, and let the stiffness $\alpha(t)$ alternate periodically between $\alpha_1$ on layers of duration $\tau_1$ and $\alpha_2$ on layers of duration $\tau_2$ (Figure~\ref{fig:laminate}(a)), so that the period is $P=\tau_1+\tau_2$. Because the material is homogeneous in space, we can look for Fourier modes $u=T(t)\,e^{ikx}$, and $T$ then satisfies the Hill equation $T''+k^2\alpha(t)\,T=0$, with $T$ and $T'$ continuous at the temporal interfaces. Because $\alpha$ is periodic, it is classical \cite{CassedyOliner1963,MagnusWinkler1966,LurieBook2017,Movchan2022} that this equation has solutions that are multiplied by a constant over each period, $T(t+P)=\lambda\,T(t)$, where the Floquet multipliers $\lambda$ are the roots of
\begin{equation}\label{eq:trace}
\lambda+\frac1\lambda=2\cos\varphi_1\cos\varphi_2-\Big(\frac{c_1}{c_2}+\frac{c_2}{c_1}\Big)\sin\varphi_1\sin\varphi_2,\qquad c_j=\sqrt{\alpha_j},\quad \varphi_j=c_jk\tau_j.
\end{equation}
After $m$ periods such a solution has been multiplied by $\lambda^m$. Since $m\approx t/P$, the corresponding mode behaves like $|\lambda|^{t/P}=e^{(t/P)\ln|\lambda|}$, up to a factor that is the same in every period, so that its growth is decided by $|\lambda|$. If the right-hand side of \eqref{eq:trace} is at most $2$ in absolute value, the two multipliers are $e^{\pm i\theta}$, of modulus one, and the mode oscillates. If it exceeds $2$ in absolute value, the multipliers $\lambda$ and $1/\lambda$ are real, with $|\lambda|>1$, and the mode grows by the factor $|\lambda|$ per period, that is, exponentially in time at the rate $\ln|\lambda|/P$. The wavenumbers $k$ for which this happens form the band gaps of the laminate, and a wave whose spectrum meets a band gap grows exponentially in time (Figure~\ref{fig:laminate}(b)).

\begin{figure}[ht]
\centering
\panel{0.333\textwidth}{\includegraphics{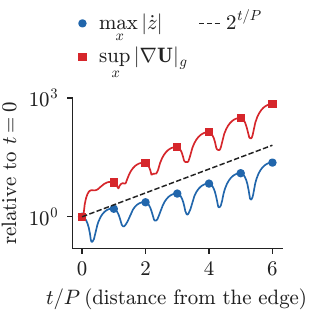}\\ (a)}\hfill
\panel{0.333\textwidth}{\includegraphics{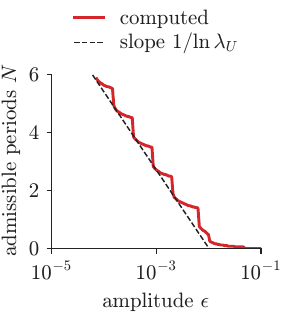}\\ (b)}\hfill
\panel{0.333\textwidth}{\includegraphics{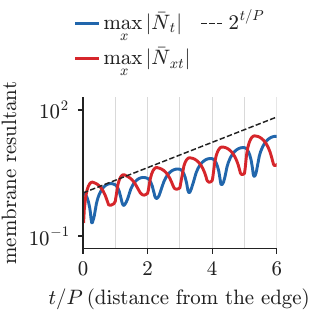}\\ (c)}
\caption{Mechanics of the saddle layered along $t$ of Figure~\ref{fig:laminate}, with the data of Figure~\ref{fig:laminate}(b). (a) $\max_x|\zd|$ (blue) and $\sup_x|\nabla\bU|_g$ (red) against the distance from the edge, relative to $t=0$, and $2^{t/P}$, the growth of the mode $\cos x$. The markers are their values at the ends of the periods, $t=mP$, from which the factors per period below are taken. Over the first period $\sup_x|\nabla\bU|_g$ grows by the factor $7.4$, and over the next five periods by $3.05$, $2.53$, $2.39$, $2.29$ and $2.23$, and a fit for $t>P$ gives $\lambda_U=2.35$. (b) Distance from the edge, in periods, up to which the strain stays below $\delta=10^{-3}$, against the amplitude $\epsilon$, computed from (a): $0.46$, $2.71$ and $5.65$ periods for $\epsilon=10^{-2}$, $10^{-3}$ and $10^{-4}$. The dashed line has the slope $1/\ln\lambda_U$ of the scaling \eqref{eq:linear}, with $\lambda_U=2.35$. (c) The largest normal and shear resultants, $\max_x|\bar N_t|$ and $\max_x|\bar N_{xt}|$, against the distance from the edge, with $2^{t/P}$ for reference. Note that $\bar N_x=\alpha\bar N_t$. The edge carries the normal force $\max|\bar N_t|=1.06$ and no shear. At $t=6P$, $\max|\bar N_t|=23.5$. The shear oscillates within each period and grows with the normal force, up to $24.3$ for $t\le6P$.}
\label{fig:mech}
\end{figure}

\subsubsection{The surface} By \eqref{eq:ab}, with $\beta=1$, the surface is
\begin{equation}\label{eq:layered}
f(x,t)=-\tfrac12x^2+b(t),\qquad b(t)=\int_0^t(t-s)\,\alpha(s)\,\dd s .
\end{equation}
On a layer $t_m\le t<t_{m+1}$ with stiffness $\alpha_m$, $b(t)=b(t_m)+b'(t_m)(t-t_m)+\frac{\alpha_m}{2}(t-t_m)^2$, with $b'(t_{m+1})=b'(t_m)+\alpha_m(t_{m+1}-t_m)$: $b$ is a chain of parabolas glued with continuous slope, and the surface is a saddle whose Hessian entry $f_{tt}$ alternates between $\alpha_1$ and $\alpha_2$, with $K=-\alpha(t)/(1+x^2+b'(t)^2)^2$ (Figure~\ref{fig:laminate}(c)). Across the interfaces $t=t_m$ only $\alpha$ jumps, as required by the rank-one condition \eqref{eq:rank1}. The wave of Figure~\ref{fig:laminate}(b) is a bending of this surface: \emph{the saddle layered along $t$ admits bendings whose vertical component grows exponentially away from the edge $t=0$}, in the example of Figure~\ref{fig:laminate} by a factor that tends to two per period. This is the first example in which a bending grows exponentially away from the edge: a support that moves the edge $t=0$ (Section~\ref{sec:surf2mat}) produces a deflection that grows at every period of the layering. We use it to discuss what such growth means for a shell.

\subsubsection{The deformed shell}

\paragraph{The full displacement.} The horizontal displacements follow from $\zd$ by quadrature (Section~\ref{sec:isometries}). For the surface \eqref{eq:layered}, with $b'(0)=0$, $\zd_t(x,0)=0$ and a bending that vanishes for large $|x|$, one may take
\begin{equation}\label{eq:U12}
U_1(x,t)=\int_{-\infty}^x\xi\,\zd_\xi(\xi,t)\,\dd\xi,\qquad U_2(x,t)=-\int_0^tb'(s)\,\zd_t(x,s)\,\dd s,
\end{equation}
as one checks by substitution in \eqref{eq:i-iii}. Through the slope $b'(t)$, which grows linearly in $t$, the horizontal displacement $U_2$ grows faster than $\zd$.

\paragraph{How far from the edge the linear theory holds.} The bending cannot grow indefinitely away from the edge, because the theory is linear: $\bX+\epsilon\bU$ is an isometry only to first order in $\epsilon$. By \eqref{eq:lengths}, the relative change of length of a material line element $\dd\bX$ is $(1+\epsilon^2|\dd\bU|^2/|\dd\bX|^2)^{1/2}-1\leq\frac12\epsilon^2|\nabla\bU|_g^2$, where
\begin{equation}\label{eq:gradU}
|\nabla\bU|_g^2=\max_{(\dd x,\dd t)\neq0}\frac{|\dd\bU|^2}{|\dd\bX|^2}
\end{equation}
is the largest eigenvalue of $(\nabla\bU)^T\nabla\bU$ relative to the metric $\mathbf g=\mathbf I+\nabla f\otimes\nabla f$. For a strain tolerance $\delta$ we require $\frac12\epsilon^2\sup|\nabla\bU|_g^2\leq\delta$. On the saddle layered along $t$, $\sup_x|\nabla\bU|_g$ grows faster than $\max_x|\zd|$ (Figure~\ref{fig:mech}(a)), because the slope $f_t=b'(t)$ of the surface grows linearly in $t$ and enters $\bU$ through \eqref{eq:U12}: a vertical deflection on a steep part of the saddle requires a large horizontal displacement to remain isometric. For the same reason the growth is largest over the first period: at the edge $b'=0$, so that $U_2=0$, and $U_2$ is switched on by the slope. Farther from the edge the factor per period decreases slowly. The distance from the edge up to which the strain stays below $\delta$ is therefore read off the computed $\sup_x|\nabla\bU|_g$ (Figure~\ref{fig:mech}(b)). If $\sup|\nabla\bU|_g$ grows by a factor $\lambda_U$ per period, each factor $\lambda_U$ uses one period of the margin $\sqrt{2\delta}/\epsilon$, and the distance, in periods, scales as
\begin{equation}\label{eq:linear}
N\approx\frac{\ln(1/\epsilon)}{\ln\lambda_U}+\text{const},
\end{equation}
so that a tenfold decrease of $\epsilon$ extends the linear regime by about $\ln10/\ln\lambda_U$ periods. This is a heuristic scaling: the constant depends on the growth near the edge, and $\lambda_U$ varies slowly with the distance, so that \eqref{eq:linear} describes how the distance changes with $\epsilon$, not the distance itself. Figure~\ref{fig:laminate}(d) shows the deformed surface, with an amplitude far outside this regime chosen for visibility. Farther from the edge a nonlinear isometric continuation is needed. It is governed by a Monge--Amp\`ere equation that remains hyperbolic, since isometries preserve $K<0$ \cite{HanHong2006}, but its existence on a given domain requires its own hypotheses, which we do not address.

\paragraph{Membrane forces.} If $\bar N_x$, $\bar N_t$, $\bar N_{xt}$ are the projections of the membrane forces on the $(x,t)$ plane and $p$ is the vertical load per unit projected area, the horizontal equilibrium equations are satisfied by Pucher's stress function $\Psi$, with $\bar N_x=\Psi_{tt}$, $\bar N_t=\Psi_{xx}$, $\bar N_{xt}=-\Psi_{xt}$, and the vertical equilibrium becomes \cite{Pucher1934,Flugge1973}
\begin{equation}\label{eq:pucher}
f_{tt}\,\Psi_{xx}-2f_{xt}\,\Psi_{xt}+f_{xx}\,\Psi_{tt}=-p ,
\end{equation}
with the operator of \eqref{eq:darboux0}. This is the static--geometric analogy of shell theory (see also \cite{Nassar2026}). The shared operator does not make the bending and the membrane forces the same observable: they solve two boundary-value problems with the same principal part. When $p=0$ and forces are applied only along the edge $t=0$, the normal force $\bar N_t(x,0)=\Psi_{xx}(x,0)$ and the shear $\bar N_{xt}(x,0)=-\Psi_{xt}(x,0)$ determine $\Psi$ and $\Psi_t$ at $t=0$ up to an affine function, which carries no force. Hence \emph{$\Psi$ is a wave in the same material as the bending}, with data set by the edge loads. In Figure~\ref{fig:mech}(c) the edge $t=0$ of the saddle layered along $t$ carries the normal force $\bar N_t(x,0)=\partial_x^2u(x,0)$, with $u(x,0)$ the data of Figure~\ref{fig:laminate}(b), and no shear, so that $\Psi$ has the same data as the bending. All three resultants grow away from the loaded edge, and these forces must be supplied as reactions by a support at the far edge. This does not contradict Saint-Venant's principle, which concerns elliptic problems: in the membrane model of a shell with $K<0$ the equilibrium is hyperbolic, and loads travel along the asymptotic curves without decay \cite{SanchezPalencia1993}. The layering adds growth to this transport.

\subsection{Sharp and graded space--time checkerboards correspond to translation surfaces with periodic Hessian profiles}\label{sec:checker}

\subsubsection{The material} 
\begin{figure}[ht]
\centering
\panel{0.24\textwidth}{\includegraphics{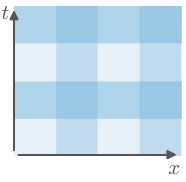}\\ (a)}\hfill
\panel{0.24\textwidth}{\includegraphics{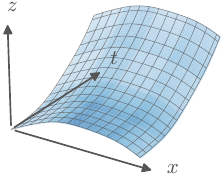}\\ (b)}\hfill
\panel{0.24\textwidth}{\includegraphics{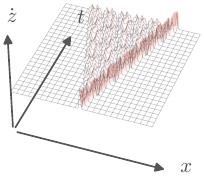}\\ (c)}\hfill
\panel{0.24\textwidth}{\includegraphics{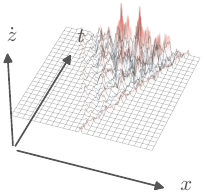}\\ (d)}
\caption{Sharp space--time checkerboards. (a) A checkerboard \eqref{eq:checker}: density layered in space (vertical shading) and stiffness layered in time (horizontal shading). (b) The corresponding translation surface \eqref{eq:checker_surface} on $|x|\le2$, $0\le t\le4$, shaded by its Gaussian curvature. (c) The bending, or wave, for $\alpha_m,\beta_j\in\{1,3\}$: no exponential growth. (d) For $\alpha_m\in\{1,6\}$, $\beta_j\in\{1,3\}$: exponential growth. Both are shown on $-19\le x\le17$, $0\le t\le12$, with different vertical scales: $\max_x|\zd|$ is $1$ in (c) and $8.0$ in (d). Quantitative data are in Figures~\ref{fig:bands} and~\ref{fig:growth}.}
\label{fig:checker}
\end{figure}

Consider a space--time checkerboard, that is, a material whose properties change both in space and in time, so that the space--time plane is divided into cells (Figure~\ref{fig:checker}(a)). The changes may be instantaneous, as in the sharp checkerboards of \cite{LurieWeekes2006,MiltonMattei2017}, or smooth, as in the functionally graded checkerboards of \cite{Lurie2017,Sanguinet2017}. We take the stiffness periodic in time and the density periodic in space, $\alpha=\alpha(t)$ and $\beta=\beta(x)$. By Section~\ref{sec:which}, these checkerboards without coupling are exactly the ones that correspond to surfaces.

The same separable structure appears in the spatiotemporal photonic crystals of Sharabi et al.~\cite{Sharabi2022}, whose permittivity is a product $\varepsilon(z,t)=\varepsilon_0\,\varepsilon_z(z)\,\varepsilon_t(t)$: setting $u=\varepsilon_t E$ in $E_{zz}=c^{-2}\varepsilon_z(\varepsilon_tE)_{tt}$ gives $\partial_z\big(\varepsilon_t^{-1}u_z\big)=\partial_t\big(c^{-2}\varepsilon_z u_t\big)$, which is \eqref{eq:wave0} with $\alpha=1/\varepsilon_t(t)$ and $\beta=\varepsilon_z(z)/c^2$, and with the same interface conditions (continuity of the electric displacement and of the magnetic flux density across temporal interfaces, and of the electric and magnetic fields across spatial ones). These crystals are therefore the bending problems of translation surfaces with $b''=1/\varepsilon_t$ and $a''=-\varepsilon_z/c^2$.

As in \cite{Reddy2026}, where closed-form bending modes of translation surfaces are constructed, we separate variables. With $u=X(x)\,T(t)$, the wave equation $\alpha(t)u_{xx}=\beta(x)u_{tt}$ separates into two Hill equations \cite{Hill1886,MagnusWinkler1966} with the separation constant $\Lambda$, which in a homogeneous material equals $k^2/\beta=\omega^2/\alpha$ for a wave $e^{i(kx-\omega t)}$,
\begin{equation}\label{eq:hill}
X''+\Lambda\,\beta(x)\,X=0,\qquad T''+\Lambda\,\alpha(t)\,T=0,
\end{equation}
with $X$, $X'$ continuous at the spatial interfaces (continuity of $u$ and of $\alpha u_x$, since $\alpha$ does not depend on $x$) and $T$, $T'$ continuous at the temporal ones (continuity of $u$ and of $\beta u_t$, since $\beta$ does not depend on $t$). Let $M_x(\Lambda)$ and $M_t(\Lambda)$ be the monodromy matrices of the two equations over one period (two cells). Both have unit determinant, because the equations have no first-derivative term and $X$, $X'$, $T$, $T'$ are continuous, so that the Wronskian of two solutions is constant. Let $g(\Lambda)=\operatorname{arccosh}\big(|\tr M_t(\Lambda)|/2\big)$ when $|\tr M_t|>2$ and $g=0$ otherwise. The spatial pass bands are the set $\Sigma_x$ of $\Lambda\ge0$ with $|\tr M_x(\Lambda)|\le2$, where the spatial equation has bounded Bloch solutions, and the temporal gaps are the values of $\Lambda$ with $|\tr M_t(\Lambda)|>2$, where the temporal equation has a solution that grows by the factor $e^{g(\Lambda)}$ per period. We measure the size of a solution by the energy norm $\|u(\cdot,t)\|_E^2=\int(u_x^2+\beta u_t^2)\,\dd x$, and in the figures by the norm $\|(u_x,u_t)\|=\big(\int(u_x^2+u_t^2)\,\dd x\big)^{1/2}$, which is equivalent to it because $\beta$ is bounded between positive constants.

Separating variables in the same way, Sharabi et al.~\cite{Sharabi2022} showed that a temporal gap amplifies waves while an overlapping spatial gap can reduce or suppress the amplification. The next proposition states this mechanism for data of finite energy on the line.

\begin{proposition}[Band-overlap criterion]\label{prop:criterion}
Let $\alpha(t)$ and $\beta(x)$ be periodic, piecewise smooth and bounded between positive constants. Then \eqref{eq:wave0} on the line has solutions of finite energy that grow exponentially in time if and only if a spatial pass band meets a temporal gap. Their growth rate per period is then at most $\sup_{\Sigma_x}g$, and there are solutions that grow at a rate arbitrarily close to it. Without such an overlap the energy norm grows at most linearly in time.
\end{proposition}

\begin{proof}
Data of finite energy are superpositions of spatial Bloch modes $X$ with $\Lambda\in\Sigma_x$ \cite{MagnusWinkler1966}, and each mode evolves in time by the second equation in \eqref{eq:hill}, so that over $n$ periods its time dependence $(T,T')$ is multiplied by $M_t(\Lambda)^n$. If $\Lambda$ also lies in a temporal gap, $M_t$ has a real multiplier with $|\lambda|=e^{g(\Lambda)}>1$, and superpositions of Bloch modes concentrated near such $\Lambda$ grow at the rate $g(\Lambda)$ per period. Conversely, since $M_t$ has unit determinant, $M_t^n=U_{n-1}\big(\tfrac12\tr M_t\big)M_t-U_{n-2}\big(\tfrac12\tr M_t\big)\mathbf I$, and the Chebyshev polynomials of the second kind satisfy $\big|U_n\big(\tfrac12\tr M_t\big)\big|\le(n+1)\,e^{ng}$: each component grows at most like $n\,e^{ng(\Lambda)}$, and at most linearly where $g(\Lambda)=0$. These bounds are uniform in $\Lambda$, because the energy $E=\Lambda\alpha|T|^2+|T'|^2$ changes over one period by a factor independent of $\Lambda$: $E'=\Lambda\alpha'|T|^2$, so that $|E'|\le(|\alpha'|/\alpha)\,E$, where $\alpha$ is smooth, and $E$ is multiplied by the ratio of the values of $\alpha$ after and before a jump.
\end{proof}

Without overlap the energy norm grows at most linearly, and linear growth does occur: when the temporal and spatial profiles coincide, in our notation $\alpha\propto\beta$ with matched periods, all gaps close and Sharabi et al.\ found the energy to grow linearly in time.

\begin{figure}[ht]
\centering
\panel{0.48\textwidth}{\includegraphics{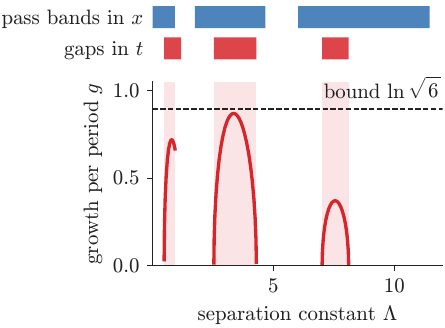}\\ (a)}\hfill
\panel{0.48\textwidth}{\includegraphics{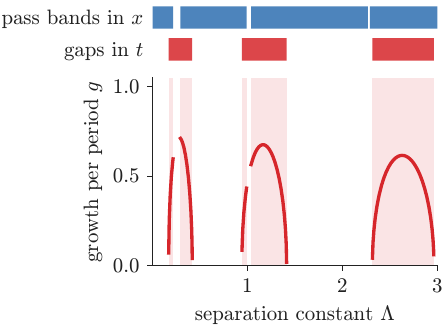}\\ (b)}\\[6pt]
\panel{0.48\textwidth}{\includegraphics{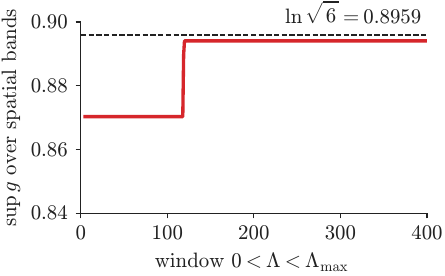}\\ (c)}
\caption{Band overlap. In (a) and (b), the two rows at the top mark, on the axis of the separation constant $\Lambda$, the spatial pass bands, where $X$ is a bounded Bloch mode, and the temporal gaps, where $T$ grows. Their overlaps are shaded in the lower part, where the curve gives the growth per period $g(\Lambda)$ of the components present in data of finite energy. (a) Checkerboard with $\alpha_m\in\{1,6\}$, $\beta_j\in\{1,3\}$, in which spatial pass bands meet temporal gaps, so that exponentially growing waves exist. The dashed line is the bound $\ln\sqrt6$ of Proposition~\ref{prop:bound}. (b) Graded checkerboard \eqref{eq:graded} with $\eta_x=0.3$, $\eta_t=0.9$, rate per period $2\pi$. The largest rate for $0<\Lambda<3$ is $0.7128$, at the band edge $\Lambda=0.292957$. (c) Supremum of $g$ over the spatial bands in the window $0<\Lambda<\Lambda_{\max}$, approaching the bound: $0.8703$ per period at $\Lambda=3.3546$ for $\Lambda_{\max}=60$, $0.8941$ at $\Lambda=119.380$ for $\Lambda_{\max}=400$, and the supremum $\ln\sqrt6=0.8959$.}
\label{fig:bands}
\end{figure}

\begin{figure}[ht]
\centering
\panel{0.48\textwidth}{\includegraphics{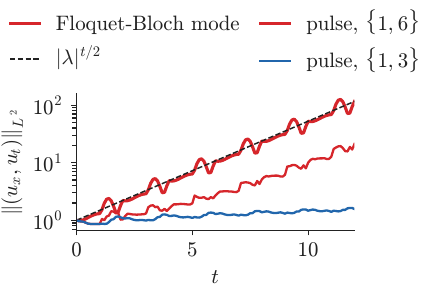}\\ (a)}\hfill
\panel{0.48\textwidth}{\includegraphics{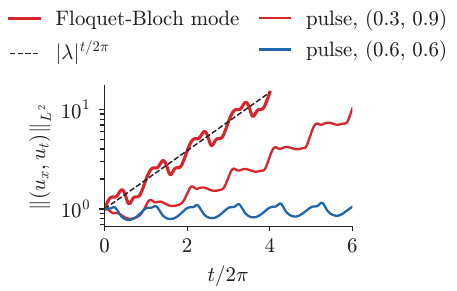}\\ (b)}
\caption{The norm $\|(u_x,u_t)\|$ against $t$, relative to $t=0$, compared with the predicted Floquet growth (dashed). (a) Checkerboard with $\beta_j\in\{1,3\}$: the Bloch mode at $\Lambda=3.0022$ for $\alpha_m\in\{1,6\}$, where $\tr M_x=0$, so that the mode is periodic over four spatial periods, with multiplier $2.2098$. Also shown is the right-going pulse $u(x,0)=\exp(-((x+1.2)/0.25)^2)$, $u_t(x,0)=-c(x,0)\,u_x(x,0)$ with $c(x,0)=\sqrt{\alpha(0)/\beta(x)}$, for $\alpha_m\in\{1,6\}$ and $\{1,3\}$. For $\{1,6\}$, $\max_x|u|$ is $0.87$ at $t=1$ and $7.96$ at $t=11$, and the norm of the pulse grows at the rate $0.63$ per period for $t>4$. The pulse grows more slowly than the Bloch mode, because it projects on many values of $\Lambda$. For $\{1,3\}$ there is no exponential growth: $\max_x|u|$ stays between $0.82$ and $0.88$ for $1\le t\le12$, and the energy grows slowly, $\|u\|_E^2$ being $1.41$, $1.88$ and $2.39$ times its initial value at $t=4$, $8$ and $12$, consistent with the linear growth found in \cite{Sharabi2022} for coincident profiles. (b) Graded checkerboard: the Bloch mode at $\Lambda=1.1479$ (Bloch phase $\pi/8$, multiplier $1.9635$) for $(\eta_x,\eta_t)=(0.3,0.9)$, and the right-going pulse $u(x,0)=\exp(-((x+4)/0.8)^2)$, $u_t(x,0)=-c(x,0)\,u_x(x,0)$, for $(0.3,0.9)$ and $(0.6,0.6)$.}
\label{fig:growth}
\end{figure}

\paragraph{Sharp checkerboards.} In a sharp checkerboard the stiffness is layered in time and the density in space,
\begin{equation}\label{eq:checker}
\alpha=\alpha_m,\quad m\le t<m+1,\qquad \beta=\beta_j,\quad j\le x<j+1,
\end{equation}
with $\alpha_m$ and $\beta_j$ alternating between two positive values, so that the checkerboard has four phases, the combinations $(\alpha_m,\beta_j)$ (Figure~\ref{fig:checker}(a)). Four-phase checkerboards may or may not support growth depending on their phases \cite{MatteiMilton2017,MiltonMattei2017}. For some choices of the four values a spatial pass band meets a temporal gap, and the material supports exponentially growing waves (Figure~\ref{fig:bands}(a)). If $\alpha$ and $\beta$ take the same two values, the two equations in \eqref{eq:hill} coincide up to a shift, the spatial pass bands are the temporal pass bands, and by Proposition~\ref{prop:criterion} there is no exponential growth. At the band edges, however, $M_t$ has here trace $\pm2$ without being $\pm\mathbf I$, so that the corresponding modes grow linearly, and for a pulse in this checkerboard the energy grows slowly (Figure~\ref{fig:growth}(a)).

\begin{proposition}[Growth bound]\label{prop:bound}
Let $\alpha(t)$ take the two values $\alpha_1<\alpha_2$ on the two layers of each period, of arbitrary durations, and let $\beta$ be independent of $t$. Then for every $\Lambda>0$ the growth per period $g(\Lambda)$ of the temporal factor satisfies
\begin{equation}\label{eq:bound}
g(\Lambda)\leq\ln r=\tfrac12\ln\frac{\alpha_2}{\alpha_1},\qquad r=\sqrt{\alpha_2/\alpha_1}.
\end{equation}
The bound is sharp: for some checkerboards \eqref{eq:checker} the supremum of $g$ over the spatial pass bands equals $\ln r$.
\end{proposition}

\begin{proof}
The trace has the form of the right-hand side of \eqref{eq:trace} with $\varphi_j=\sqrt{\Lambda\alpha_j}\,\tau_j$ and $\frac12(c_1/c_2+c_2/c_1)=\frac12(r+1/r)=:\varrho\geq1$. Then
\[
|\tr M_t|=|2\cos\varphi_1\cos\varphi_2-2\varrho\sin\varphi_1\sin\varphi_2|\leq2\varrho\big(|\cos\varphi_1\cos\varphi_2|+|\sin\varphi_1\sin\varphi_2|\big)\leq2\varrho,
\]
the last step by the Cauchy--Schwarz inequality for the unit vectors $(|\cos\varphi_j|,|\sin\varphi_j|)$. Since the multipliers satisfy $|\lambda|+1/|\lambda|=|\tr M_t|\leq r+1/r$, we have $|\lambda|\leq r$, which is \eqref{eq:bound}. To show that the bound is sharp, take $\alpha_m\in\{1,6\}$ and $\beta_j\in\{1,3\}$ in \eqref{eq:checker}, so that $r=\sqrt6$. Then $|\tr M_t|=2\varrho$ when $\varphi_1=\sqrt\Lambda$ and $\varphi_2=\sqrt{6\Lambda}$ are both odd multiples of $\pi/2$. If moreover $\sqrt\Lambda\equiv\pi/2\pmod\pi$, then $\tr M_x=\mp\frac{4}{\sqrt3}\sin\big(\sqrt{3\Lambda}\big)$, which lies in $[-2,2]$ when $\sin\sqrt{3\Lambda}$ is small. Since $1$, $\sqrt6$ and $\sqrt3$ are linearly independent over the rationals, by Kronecker's theorem the points $\sqrt\Lambda\,(1,\sqrt6,\sqrt3)/\pi$ come arbitrarily close, modulo $1$, to $(\frac12,\frac12,0)$ as $\Lambda$ varies. Hence there are $\Lambda$ in the spatial pass bands with $g(\Lambda)$ arbitrarily close to $\ln r$. Together with \eqref{eq:bound}, this shows that the supremum of $g$ over the spatial pass bands equals $\ln r$. In this example the supremum is not attained, because $\sqrt\Lambda$ and $\sqrt{6\Lambda}$ cannot both be odd multiples of $\pi/2$, $\sqrt6$ being irrational (Figure~\ref{fig:bands}(c)).
\end{proof}

\begin{figure}[ht]
\centering
\panel{0.32\textwidth}{\includegraphics{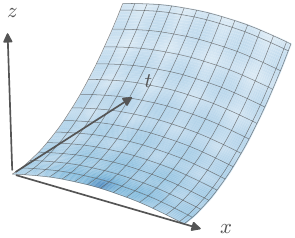}\\ (a)}\hfill
\panel{0.32\textwidth}{\includegraphics{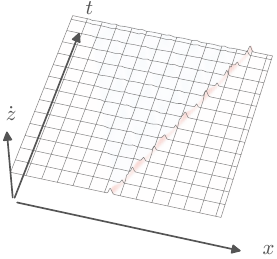}\\ (b)}\hfill
\panel{0.32\textwidth}{\includegraphics{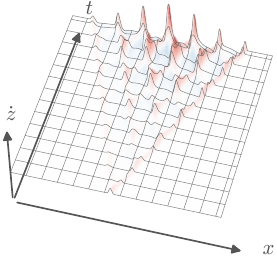}\\ (c)}
\caption{Graded checkerboards and the rippled saddle. (a) The rippled saddle \eqref{eq:rippled} for $\eta_x=\eta_t=0.6$, shaded by its Gaussian curvature. (b) Its bending, or the wave in the graded checkerboard \eqref{eq:graded}: no exponential growth. (c) For $\eta_x=0.3$, $\eta_t=0.9$ the bending grows. The data are the right-going pulse of Figure~\ref{fig:growth}(b). Here $\max_x|\zd|$ is $0.92$ at $t=6\pi$ and $0.86$ at $t=12\pi$ in (b), and $1.11$ at $t=6\pi$ and $5.56$ at $t=12\pi$ in (c). Panel (a) is shown on $|x|\le4\pi$, $0\le t\le12\pi$, and (b,c) on $-48\le x\le44$, $0\le t\le12\pi$. Quantitative data are in Figure~\ref{fig:growth}(b).}
\label{fig:graded}
\end{figure}

\paragraph{Graded checkerboards.} In a graded checkerboard the sharp layers are replaced by smooth modulations,
\begin{equation}\label{eq:graded}
\alpha=1-\eta_t\cos t,\qquad \beta=1+\eta_x\cos x,\qquad 0\le\eta_x,\eta_t<1.
\end{equation}
Proposition~\ref{prop:criterion} holds with the Mathieu equations $X''+\Lambda(1+\eta_x\cos x)X=0$ and $T''+\Lambda(1-\eta_t\cos t)T=0$, of period $2\pi$. If $\eta_x=\eta_t$, the second equation is the first one translated by $\pi$, since $1-\eta\cos t=1+\eta\cos(t-\pi)$, so their bands coincide and there is no exponential growth. For $\eta_x=0.3$, $\eta_t=0.9$ a spatial pass band meets a temporal gap (Figure~\ref{fig:bands}(b)), and the material supports exponentially growing waves (Figures~\ref{fig:growth}(b) and~\ref{fig:graded}). We have no closed-form bound on the rate in this case.

\subsubsection{The surface} By \eqref{eq:ab}, the surfaces that come from these checkerboards are the translation surfaces $f=a(x)+b(t)$ with periodic Hessian profiles $b''=\alpha$ and $-a''=\beta$. Read on the surface, Proposition~\ref{prop:criterion} says that \emph{a translation surface whose Hessian profiles are periodic admits bendings that grow exponentially away from the edge if and only if a pass band of its Hessian profile in $x$ meets a band gap of its Hessian profile in $t$}, although particular data can avoid the growing components. The surface $f(x,t)=a(x)+b(t)$ that comes from the sharp checkerboard \eqref{eq:checker} has
\begin{equation}\label{eq:checker_surface}
\begin{aligned}
a(x)&=a(j)+a'(j)(x-j)-\tfrac{\beta_j}{2}(x-j)^2,&& j\le x<j+1,\\
b(t)&=b(m)+b'(m)(t-m)+\tfrac{\alpha_m}{2}(t-m)^2,&& m\le t<m+1,
\end{aligned}
\end{equation}
a patchwork of hyperbolic paraboloids glued with continuous tangent planes, with $K=-\alpha_m\beta_j/(1+f_x^2+f_t^2)^2$ (Figure~\ref{fig:checker}(b)). Its bendings for the two choices of phases above are shown in Figure~\ref{fig:checker}(c,d). The surface that comes from the graded checkerboard \eqref{eq:graded} is
\begin{equation}\label{eq:rippled}
f(x,t)=\tfrac12\big(t^2-x^2\big)+\eta_x\cos x+\eta_t\cos t,\qquad K=-\frac{(1+\eta_x\cos x)(1-\eta_t\cos t)}{\big(1+f_x^2+f_t^2\big)^2},
\end{equation}
a saddle with two ripples, for which $f_{tt}=1-\eta_t\cos t$ and $-f_{xx}=1+\eta_x\cos x$ (Figure~\ref{fig:graded}(a)). \emph{The rippled saddle admits no exponentially growing bendings when the two ripples have the same depth, and admits them when the ripple in $t$ is deep enough compared with the one in $x$.}

\subsection{Travelling laminates correspond to a saddle with a travelling ripple}\label{sec:moving}

Finally, we consider materials with a coupling, $w\neq0$, whose properties travel at a speed $V$. We first state a general fact on travelling modulations.

\subsubsection{Travelling modulations}

A material whose properties depend only on $x-Vt$ comes from a surface only if its three properties are tied to one profile.

\begin{proposition}[Travelling modulations]\label{prop:travel}
Let $\alpha$, $\beta$ and $w$ depend only on $\xi=x-Vt$, with $V\geq0$, and satisfy \eqref{eq:cancel}. Then
\begin{equation}\label{eq:travel_compat}
w+V\beta=C_2,\qquad \alpha+V^2\beta=C_1
\end{equation}
for constants $C_1$, $C_2$, so that only one profile is free, and $\alpha-2wV-\beta V^2=C_1-2VC_2$ is constant.
\end{proposition}

\begin{proof}
On functions of $\xi$, $\partial_x=\dd/\dd\xi$ and $\partial_t=-V\,\dd/\dd\xi$, so \eqref{eq:cancel} reads $\alpha'-Vw'=0$ and $-V\beta'-w'=0$. Integrating the second gives $w+V\beta=C_2$, and then $\alpha'=Vw'=-V^2\beta'$ gives $\alpha+V^2\beta=C_1$. With $\partial_x=\partial_\xi$ and $\partial_t=\partial_s-V\partial_\xi$ we have $u_{xx}=u_{\xi\xi}$, $u_{xt}=u_{\xi s}-Vu_{\xi\xi}$ and $u_{tt}=u_{ss}-2Vu_{\xi s}+V^2u_{\xi\xi}$, so that, the first order terms being absent, the principal part of \eqref{eq:willis_expanded} becomes $(\alpha-2wV-\beta V^2)u_{\xi\xi}+2(w+V\beta)u_{\xi s}-\beta u_{ss}$, and by \eqref{eq:travel_compat}
\begin{equation}\label{eq:regime}
\alpha-2wV-\beta V^2=\big(C_1-V^2\beta\big)-2V\big(C_2-V\beta\big)-V^2\beta=C_1-2VC_2 .
\end{equation}
\end{proof}

In the moving frame $\xi=x-Vt$, $s=t$, as in \cite{LurieBook2017,NassarXu2017}, the wave equation of such a material becomes
\begin{equation}\label{eq:moving_general}
\big(C_1-2VC_2\big)\,u_{\xi\xi}+2C_2\,u_{\xi s}-\beta(\xi)\,u_{ss}=0,
\end{equation}
and the modulation is subsonic, sonic or supersonic according to whether the coefficient $C_1-2VC_2$ of $u_{\xi\xi}$ is positive, zero or negative. By \eqref{eq:regime}, this coefficient equals $\alpha-2wV-\beta V^2=-\beta(V-c_+)(V-c_-)$, where $c_\pm$ are the characteristic speeds \eqref{eq:speeds} \cite{CassedyOliner1963,NassarXu2017}. Since $\alpha$ and $\beta$ are positive, $c_-<0\le V$, so that its sign is that of $c_+-V$, and the modulation is subsonic, sonic or supersonic according to whether $V<c_+$, $V=c_+$ or $V>c_+$. Since $C_1-2VC_2$ is constant, a material that comes from a surface is subsonic, sonic or supersonic everywhere, whereas for a general travelling modulation a uniform regime has to be assumed \cite{NassarXu2017}. The regime in which the modulation is faster than the waves in some regions and slower in others, the interluminal regime of electromagnetism \cite{Li2026}, therefore cannot be obtained from a surface.

The proposition has a geometric reading. If $f=f_0+\eta\,\varphi(x-Vt)$, the Hessian of the ripple is $\eta\varphi''\,(1,-V)\otimes(1,-V)$, which vanishes on the direction $(V,1)$ of its crests. The coefficient \eqref{eq:regime} is $f_{tt}+2f_{xt}V+f_{xx}V^2$, the second fundamental form evaluated on $(V,1)$, which is, up to a positive factor, the normal curvature of the surface along the crests: the ripple does not contribute to it, and the regime is decided by the background surface $f_0$ alone. This is a coordinate-free statement.

Across an interface $x-Vt=\text{const}$, whose tangent is parallel to $(V,1)$, the rank-one condition \eqref{eq:rank1} gives $[w]=-V[\beta]$ and $[\alpha]=-V^2[\beta]$, in agreement with \eqref{eq:travel_compat}.

\subsubsection{The material} By Proposition~\ref{prop:travel}, a travelling material that comes from a surface is determined by its density. We take $C_1=1+V^2$ and $C_2=V$, and write the density as $\beta=1-\eta\varphi''(x-Vt)$, where $\varphi$ is the profile of the ripple introduced above and $\eta>0$ is the contrast. Then
\begin{equation}\label{eq:moving_mat}
\alpha=1+\eta V^2\varphi'',\qquad \beta=1-\eta\varphi'',\qquad w=\eta V\varphi'',\qquad \alpha\beta+w^2=1-\eta\big(1-V^2\big)\varphi'',
\end{equation}
a material whose properties travel at speed $V$, with a coupling of Willis type, as in \cite{LurieBook2017,NassarChen2017,NassarXu2017,Huidobro2021}, but with stiffness, density and coupling tied as in \eqref{eq:travel_compat}. By Proposition~\ref{prop:travel}, in the frame $\xi=x-Vt$, $s=t$,
\begin{equation}\label{eq:moving_frame}
\big(1-V^2\big)u_{\xi\xi}+2V\,u_{\xi s}-\beta(\xi)\,u_{ss}=0,\qquad \beta(\xi)=1-\eta\varphi''(\xi):
\end{equation}
\emph{the modulation is subsonic everywhere for $V<1$, sonic everywhere for $V=1$ and supersonic everywhere for $V>1$}, and only the coefficient of $u_{ss}$ is modulated. Where $\beta$ jumps, \eqref{eq:moving_frame} is understood in the weak form: by Section~\ref{sec:dictionary}, applied to the lines $\xi=\text{const}$, both $u$ and the flux $(1-V^2)u_\xi+Vu_s$ are continuous across them. The two results below hold for every profile with $\beta>0$, continuous or not.

\begin{proposition}[Sonic modulations]\label{prop:sonic}
Let $V=1$ and $\beta$ be piecewise continuous with $0<\beta_{\min}\le\beta\le\beta_{\max}$, and let $B$ be a primitive of $\beta$. The general solution of \eqref{eq:moving_frame} is
\begin{equation}\label{eq:sonic}
u=G(\xi)+H\big(s+\tfrac12B(\xi)\big).
\end{equation}
For data $u(x,0)=g(x)$, $u_t(x,0)=h(x)$ with $g$ bounded and $\int|g'+h|\,\dd x$ finite,
\begin{equation}\label{eq:sonic_bound}
|u(x,t)|\le\sup|g|+\beta_{\max}\int_{\mathbb R}|g'+h|\,\dd x\qquad\text{for all }t\ge0 .
\end{equation}
\end{proposition}

\begin{proof}
For $V=1$, \eqref{eq:moving_frame} reads $2u_{\xi s}-\beta u_{ss}=0$, and the flux is $u_s$. The function $y=u_s$ is therefore continuous and satisfies $2y_\xi-\beta y_s=0$, so it is constant along the curves $\dd s/\dd\xi=-\beta/2$, that is, along $s+\frac12B(\xi)=\text{const}$: $y=H'(s+\frac12B(\xi))$ for some $H$. Integrating in $s$ gives \eqref{eq:sonic}. At $s=0$, $u=g$ and $u_s=u_t+Vu_\xi=h+g'$, so $H'(\frac12B(\xi))=h(\xi)+g'(\xi)$. Since $B$ is increasing and onto $\mathbb R$, this determines $H'$ everywhere, and, with $\sigma=\frac12B(\xi)$, $H(\sigma_1)-H(\sigma_0)=\frac12\int(h+g')\,\beta\,\dd\xi$ over the corresponding interval, so that $H$ varies by at most $\frac12\beta_{\max}\int|g'+h|\,\dd x$. We normalize $H$ so that its range is centred at zero. Then $G=g-H(\frac12B)$ and \eqref{eq:sonic} gives \eqref{eq:sonic_bound}.
\end{proof}

\paragraph{Subsonic and supersonic modulations.} That subsonic travelling modulations do not amplify waves is classical \cite{CassedyOliner1963,Cassedy1967}. For the modulations that come from surfaces it follows, for every profile and every contrast, from the standard energy argument in the moving frame, where the coefficients do not depend on $s$. Multiplying \eqref{eq:moving_frame} by $u_s$ shows that
\begin{equation}\label{eq:Emoving}
\mathcal E(s)=\frac12\int\Big[\beta(\xi)\,u_s^2+\big(1-V^2\big)u_\xi^2\Big]\dd\xi
\end{equation}
is conserved for solutions that are periodic in $\xi$ or decay as $|\xi|\to\infty$. The flux term is $u_s$ times the flux, so it is continuous where $\beta$ jumps. For $V<1$, $\mathcal E$ is positive definite, so that $u_x=u_\xi$ and $u_t=u_s-Vu_\xi$ stay bounded in energy. The same holds for every travelling modulation that comes from a surface, with $1-V^2$ replaced by $C_1-2VC_2$ in \eqref{eq:moving_general}. What the surface adds is that, by Proposition~\ref{prop:travel}, such a modulation is subsonic either everywhere or nowhere, so that the hypothesis of the argument is never violated locally. For $V>1$ the energy \eqref{eq:Emoving} is still conserved but indefinite, which leaves room for growth.

\begin{figure}[ht]
\centering
\panel{0.32\textwidth}{\includegraphics{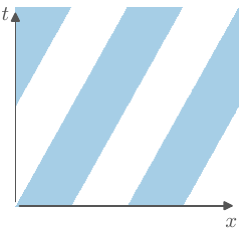}\\ (a)}\hspace{0.08\textwidth}
\panel{0.32\textwidth}{\includegraphics{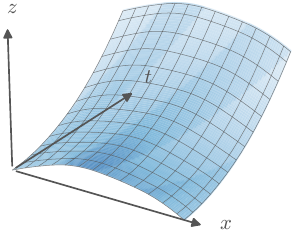}\\ (b)}
\caption{The travelling laminate and the saddle with a travelling ripple. (a) The laminate \eqref{eq:lam_phases} for $V=\frac12$: the two phases occupy oblique layers of unit width. (b) The surface \eqref{eq:moving} for $V=\frac12$ and $\eta=\frac12$, shaded by its Gaussian curvature.}
\label{fig:moving}
\end{figure}

\paragraph{The laminate.} We take $\varphi''=1$ for $0<\xi<1$ and $\varphi''=-1$ for $1<\xi<2$, repeated with period $2$. By \eqref{eq:moving_mat} the material is a two-phase laminate whose layers, of unit width, travel at speed $V$ (Figure~\ref{fig:moving}(a)):
\begin{equation}\label{eq:lam_phases}
\beta_1=1-\eta,\quad \alpha_1=1+\eta V^2,\quad w_1=\eta V\qquad\text{and}\qquad \beta_2=1+\eta,\quad \alpha_2=1-\eta V^2,\quad w_2=-\eta V .
\end{equation}
Stiffness and density are positive if and only if $\eta<1$ and $\eta V^2<1$, and we restrict to this range. Across every interface the three properties jump together, with $[w]=-V[\beta]$ and $[\alpha]=-V^2[\beta]$, as required by the rank-one condition \eqref{eq:rank1}. It is the only example in this paper in which an interface carries a jump of the coupling. A travelling laminate in which only stiffness and density alternate, as in \cite{LurieBook2017}, does not come from a surface: with $w=0$ and $V\neq0$, \eqref{eq:travel_compat} forces $\beta$, and then $\alpha$, to be constant.

\begin{figure}[ht]
\centering
\panel{0.32\textwidth}{\includegraphics{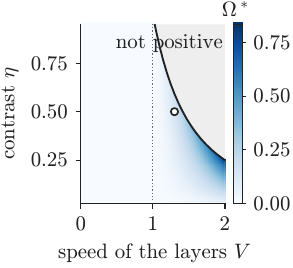}\\ (a)}\hspace{0.08\textwidth}
\panel{0.32\textwidth}{\includegraphics{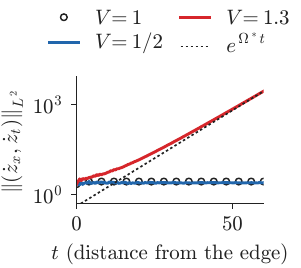}\\ (b)}
\caption{Travelling laminates \eqref{eq:lam_phases}. (a) The largest growth rate $\Omega^*$ of Proposition~\ref{prop:lam} (colour) for the laminate with layers of unit width, against the speed $V$ of the layers and the contrast $\eta$. It is zero for $V\le1$, left of the dotted line $V=1$, where the laminate is subsonic or sonic, and positive for $V>1$. It is largest near the solid curve $\eta V^2=1$. Beyond this curve (grey) the stiffness $\alpha_2$ would not be positive. The circle marks the laminate of (b), $(V,\eta)=(1.3,\frac12)$, for which $\gamma_1=1.160$, $\gamma_2=0.809$, $\varrho=1.065$ and $\Omega^*=0.1474$. (b) The norm $\|(u_x,u_t)\|$ for $\eta=\frac12$, the data $u(x,0)=\exp(-((x+1.2)/0.25)^2)$, $u_t(x,0)=0$ and $V=\frac12$ (blue), $1$ (circles) and $1.3$ (red), with $2.24\,e^{\Omega^*t}$ (dotted), the growth at the bound from the initial norm. The norm stays bounded for $V=\frac12$, is constant once the pulse has split for $V=1$, and grows exponentially, below the bound, for $V=1.3$. It is $2.24$ at $t=0$. At $t=60$ it is $2.53$ for $V=\frac12$ and $2860$ for $V=1.3$, where it grows at the rate $0.137$ between $t=40$ and $t=60$. For $V=1$ it equals $2.76$ once the pulse has split.}
\label{fig:travel}
\end{figure}

In each layer the material is homogeneous, with $\alpha_j\beta_j+w_j^2=V^2+(1-V^2)\beta_j$ by \eqref{eq:moving_mat}. We consider, more generally, layers of widths $l_1$ and $l_2$, with period $L=l_1+l_2$, on which $\beta$ takes the values $\beta_1$ and $\beta_2$, with stiffness and density positive in both layers, and we let
\begin{equation}\label{eq:lam_gamma}
\gamma_j=\sqrt{V^2+(1-V^2)\beta_j},\qquad \varrho=\frac12\Big(\frac{\gamma_1}{\gamma_2}+\frac{\gamma_2}{\gamma_1}\Big),\qquad \theta_j=\frac{\Omega\,\gamma_j\,l_j}{1-V^2}.
\end{equation}
The Bloch modes $u=e^{i(k\xi-\Omega s)}P(\xi)$, with $P$ of period $L$, are found as in Section~\ref{sec:laminate}, now in the moving frame, which is also how travelling laminates without coupling are treated \cite{LurieBook2017}. With $\mu=V\Omega/(1-V^2)$ and $u=e^{-i\Omega s}e^{i\mu\xi}Y(\xi)$, equation \eqref{eq:moving_frame} becomes $Y''+\kappa_j^2Y=0$ in layer $j$, with $\kappa_j=\Omega\gamma_j/(1-V^2)$, and the flux is $(1-V^2)\,e^{-i\Omega s}e^{i\mu\xi}\,Y'$, so that $Y$ and $Y'$ are continuous at the interfaces. The multipliers of $Y$ over one period are therefore given by \eqref{eq:trace} with the phases $\theta_j=\kappa_jl_j$, and the condition $Y(\xi+L)=e^{i(k-\mu)L}Y(\xi)$ gives the dispersion relation
\begin{equation}\label{eq:lam_disp}
\cos\Big[\Big(k-\frac{V\Omega}{1-V^2}\Big)L\Big]=\cos\theta_1\cos\theta_2-\varrho\,\sin\theta_1\sin\theta_2 .
\end{equation}
For a supersonic laminate this relation has roots with real $k$ and $\operatorname{Im}\Omega>0$, and their growth rate has a sharp bound (Figure~\ref{fig:travel}(a)).

\begin{proposition}[Growth bound for travelling laminates]\label{prop:lam}
Let $V>1$ and let $k$ be real. Then the roots of \eqref{eq:lam_disp} satisfy $\operatorname{Im}\Omega\le\Omega^*=(V^2-1)X^*$, where $X^*$ is the unique positive root of
\begin{equation}\label{eq:lam_bound}
\varrho\,\cosh(\gamma_1l_1X)\cosh(\gamma_2l_2X)+\sinh(\gamma_1l_1X)\sinh(\gamma_2l_2X)=\cosh(VLX)
\end{equation}
if $\beta_1\neq\beta_2$, and $\Omega^*=0$ if $\beta_1=\beta_2$. Equality holds exactly when the real parts of $\theta_1$ and $\theta_2$ are both odd multiples of $\pi/2$. Hence $\Omega^*$ is attained if $\gamma_1l_1/(\gamma_2l_2)$ is a ratio of two odd integers, and it is the supremum of the growth rates if this ratio is irrational.
\end{proposition}

\begin{proof}
Let $\Omega=\Omega_r+i\,\Omega_i$ with $\Omega_i>0$, $X=\Omega_i/(V^2-1)$, and let $\psi=kL+V\Omega_rL/(V^2-1)$, which is real. The left-hand side of \eqref{eq:lam_disp} is $\cos(\psi+iVLX)=\cos\psi\cosh(VLX)-i\sin\psi\sinh(VLX)$. The right-hand side is $\frac12(1+\varrho)\cos(\theta_1+\theta_2)+\frac12(1-\varrho)\cos(\theta_1-\theta_2)$. Let $\sigma$ and $\delta$ be the real parts of $\theta_1+\theta_2$ and $\theta_1-\theta_2$, and let $b=\gamma_1l_1+\gamma_2l_2$ and $b'=|\gamma_1l_1-\gamma_2l_2|$. Up to signs, the real and imaginary parts of the right-hand side are
\[
\mathcal R=p_1\cos\sigma-q_1\cos\delta,\qquad \mathcal I=p_2\sin\sigma-q_2\sin\delta,
\]
with $p_1=\frac12(1+\varrho)\cosh(bX)$, $p_2=\frac12(1+\varrho)\sinh(bX)$, $q_1=\frac12(\varrho-1)\cosh(b'X)$ and $q_2=\frac12(\varrho-1)\sinh(b'X)$. Eliminating $\psi$ from \eqref{eq:lam_disp},
\[
\frac{\mathcal R^2}{\cosh^2(VLX)}+\frac{\mathcal I^2}{\sinh^2(VLX)}=1 .
\]
For $V>1$ and $\beta_j>0$ we have $\gamma_j<V$, so $b'\le b<VL$. Since $\tanh$ is increasing, $p_2/\sinh(VLX)\le p_1/\cosh(VLX)$ and $q_2/\sinh(VLX)\le q_1/\cosh(VLX)$. The vector $(\mathcal R/\cosh(VLX),\,\mathcal I/\sinh(VLX))$ has unit length, and by the triangle inequality its length is at most $(p_1+q_1)/\cosh(VLX)$. Since $p_1+q_1$ is the left-hand side of \eqref{eq:lam_bound}, this gives
\[
\cosh(VLX)\le\varrho\,\cosh(\gamma_1l_1X)\cosh(\gamma_2l_2X)+\sinh(\gamma_1l_1X)\sinh(\gamma_2l_2X).
\]
The ratio of the right-hand side to the left-hand side equals $\varrho\geq1$ at $X=0$ and decreases to zero, because $\cosh(cX)/\cosh(VLX)$ is decreasing in $X$ for $0\le c<VL$. If $\beta_1\neq\beta_2$ then $\varrho>1$, the ratio equals one at a single point $X^*>0$, and $X\le X^*$. If $\beta_1=\beta_2$ then $\varrho=1$ and there is no solution with $X>0$. Equality in the triangle inequality requires $\cos\sigma=-\cos\delta=\pm1$, which means that the real parts of $\theta_1$ and $\theta_2$ are odd multiples of $\pi/2$. Then $\mathcal I=0$ and \eqref{eq:lam_disp} holds with $\cos\psi=\pm1$, for a real $k$. These real parts are $\Omega_r\gamma_jl_j/(1-V^2)$: both are odd multiples of $\pi/2$ for some $\Omega_r$ if and only if $\gamma_1l_1/(\gamma_2l_2)$ is a ratio of two odd integers, and if this ratio is irrational they come arbitrarily close to such values as $\Omega_r$ varies, so that, by continuity, there are roots with $\operatorname{Im}\Omega$ arbitrarily close to $\Omega^*$.
\end{proof}

For real $\Omega$ and $V<1$, \eqref{eq:lam_disp} is the dispersion relation of a laminate in space, shifted in $k$: it has band gaps in frequency, and no growth, in agreement with the conservation of \eqref{eq:Emoving}. For $V>1$ the roles of space and time are exchanged, as for the temporal laminate of Section~\ref{sec:laminate}: \emph{a saddle carrying a supersonic laminate of parabolic arcs admits bendings that grow exponentially away from the edge, at a rate that is at most $\Omega^*$ and is largest when both layers are a quarter of a wavelength thick}, that is, when both phases equal $\pi/2$, as in the example of Section~\ref{sec:laminate}. Figure~\ref{fig:travel}(a) maps $\Omega^*$ in the part of the $(V,\eta)$ plane where stiffness and density are positive: it vanishes for $V\le1$, it is positive for $V>1$, and it is largest near the curve $\eta V^2=1$, where $\gamma_2$ is small and the contrast $\varrho$ is large.

Since each layer is homogeneous, the Cauchy problem can be solved by following the characteristics from interface to interface, with no discretization of the layers (Appendix~\ref{app:numerics}). For a pulse, the norm $\|(u_x,u_t)\|$ stays bounded for a subsonic laminate, is constant once the pulse has split for a sonic one, and grows exponentially for a supersonic one, at a rate below $\Omega^*$ (Figure~\ref{fig:travel}(b)). The instability of supersonic modulations is the unstable interaction of Cassedy \cite{Cassedy1967,CassedyOliner1963}, and Proposition~\ref{prop:lam} gives its rate for the laminates that come from surfaces. The sonic case is the analogue of the luminal regime of electromagnetism, where amplification has been predicted for other modulations \cite{Galiffi2019}. For the modulations that come from surfaces, Proposition~\ref{prop:sonic} excludes it.

\subsubsection{The surface} By \eqref{eq:dictionary0}, the surface that comes from the material \eqref{eq:moving_mat} is
\begin{equation}\label{eq:moving}
f(x,t)=\tfrac12\big(t^2-x^2\big)+\eta\,\varphi(x-Vt),
\end{equation}
a saddle carrying a ripple that travels at speed $V$: indeed $f_{tt}=1+\eta V^2\varphi''$, $f_{xx}=-1+\eta\varphi''$ and $f_{xt}=-\eta V\varphi''$, with $\varphi''$ evaluated at $x-Vt$. For the laminate, the ripple $\eta\varphi$ is a chain of parabolic arcs glued with continuous tangent planes along the lines $x-Vt=\text{integer}$ (Figure~\ref{fig:moving}(b)). Read on the surface, Proposition~\ref{prop:sonic}, the conservation of \eqref{eq:Emoving} and Proposition~\ref{prop:lam} say that \emph{a saddle carrying a ripple admits no exponentially growing bendings when the ripple is subsonic or sonic, and, when it is supersonic and made of parabolic arcs, admits bendings that grow exponentially away from the edge, at a rate of at most $\Omega^*$}.

\section{Discussion and conclusions}\label{sec:conclusions}

We started from two questions, one for each subject and each answerable by the other. Can the tools that predict amplification in space--time materials tell how the shape of a shell with negative Gaussian curvature controls, and possibly amplifies, a motion imposed along its edge? And can classical surfaces provide space--time materials in which waves can be computed exactly? Both questions are answered by one observation: the Darboux equation \eqref{eq:darboux0} is the wave equation \eqref{eq:willis0} of a one-dimensional space--time material with a coupling of Willis type, whose stiffness, density and coupling are the entries of the Hessian of the surface (Theorem~\ref{thm:main}). The correspondence holds term by term, also for surfaces whose curvature jumps across curves, and it works in both directions, since a material comes from a surface exactly when the first order terms of its wave equation vanish (Proposition~\ref{prop:compat}).

Through this correspondence, each object of one theory acquires a meaning in the other. The characteristic curves of the material are the asymptotic curves of the surface, and the wave equation is hyperbolic exactly where the Gaussian curvature is negative. The interfaces of the material are curves along which the curvature of the surface jumps while its tangent plane stays continuous, so that the jump is of rank one \eqref{eq:rank1}, and the interface conditions of the material are those of the surface. Whether a travelling modulation is subsonic, sonic or supersonic is decided by the sign of the normal curvature of the surface along the crests of the modulation.

For shells, the dictionary shows that the transport of an edge motion is decided by the Hessian profiles of the surface, just as the propagation of a wave is decided by the properties of a material. On a saddle, the shape imposed on the edge is carried unchanged along the rulings, whereas on the translation surfaces of Proposition~\ref{prop:hornfamily}, such as the horn, it is carried along the asymptotic curves with a factor fixed by the shape. Amplification appears when the profiles are layered. A saddle layered along $t$, which corresponds to a temporal laminate, admits bendings that grow exponentially away from an actuated edge, and so do the membrane forces in the associated load problem. More generally, a translation surface with periodic Hessian profiles admits exponentially growing bendings if and only if a pass band of its profile in one direction meets a band gap of its profile in the other (Proposition~\ref{prop:criterion}), and for two-valued layering the growth per period is at most half the logarithm of the stiffness contrast (Proposition~\ref{prop:bound}). This gives a simple design rule: equal ripples in the two directions exclude exponential growth, while a deep enough ripple in $t$ produces it. When the ripple travels across the saddle, its speed decides. The bendings grow exponentially only when the ripple is supersonic, at a rate with a sharp bound for laminates of parabolic arcs (Proposition~\ref{prop:lam}).

For space--time materials, classical surfaces supply modulations in which waves can be computed exactly. The horn gives a material graded in space and in time that does not convert waves between the two characteristic branches, and Bluman's result identifies all translation surfaces with this property. Scherk's minimal surface gives a material with a P\"oschl--Teller barrier that is the same function in space and in time. Because the two barriers coincide, a pulse that crosses both leaves with its forward part unchanged, while a backward pulse, given in closed form, is generated only by its odd part (Theorem~\ref{thm:joint}). The same holds for every surface whose two Hessian profiles coincide and give, up to a constant, a decaying barrier without bound states. The correspondence also restricts the materials that have a surface behind them. Without coupling, the stiffness can vary only in time and the density only in space, as in space--time checkerboards and in the spatiotemporal photonic crystals of \cite{Sharabi2022}. Travelling modulations that come from surfaces are subsonic, sonic or supersonic everywhere (Proposition~\ref{prop:travel}), so that the interluminal regime, in which a modulation is faster than the waves in some regions and slower in others, cannot be obtained from a surface. In the sonic regime these modulations have an explicit and bounded solution for every profile (Proposition~\ref{prop:sonic}), in contrast with the amplification predicted in the luminal regime of other modulations \cite{Galiffi2019}.

The correspondence is kinematic and linear, and its limits should be kept in view. An infinitesimal isometry is an isometry only to first order in its amplitude, so that the growth of a bending holds up to a distance from the edge that increases only like the logarithm of the inverse amplitude \eqref{eq:linear}, and that is shortened by the growth of the slope of the surface. Beyond it, the nonlinear Darboux equation governs, and the growing bending changes the shape, hence the material, that carries it. For a shell of finite thickness, inextensional deformations cost bending energy, and how far from the edge the amplification persists then requires a shell computation.

\appendix

\section{Numerical methods}\label{app:numerics}

We use the four methods described below. Table~\ref{tab:numerics} lists, for each computation, the figure, the method and the discretization. The scripts for the simulations and for the figures were written with the assistance of the generative AI model Claude Opus~5.5 (Anthropic), following the methods described in this appendix. Their output was validated against exact solutions and by the convergence tests described below.

\begin{table}[ht]
\centering\footnotesize
\caption{The computations, their method and their discretization. CFL is the Courant number $c_{\max}\Delta t/\Delta x$.}
\label{tab:numerics}
\begin{tabular}{@{}>{\raggedright\arraybackslash}p{3.2cm}>{\raggedright\arraybackslash}p{1.7cm}>{\raggedright\arraybackslash}p{5.2cm}>{\raggedright\arraybackslash}p{5.2cm}@{}}
\toprule
Figure & Method & Grid and step & Domain, boundary, data\\
\midrule
Scherk, Fig.~\ref{fig:scherk}(b,c) & leapfrog (\ref{app:fd}) & $4000$ cells on $|x|<\pi/2$, $\Delta t=\frac14\Delta x\cos1.25$ (CFL $0.25$) & zero at $x=\pm\pi/2$; $-1.25\le t\le1.25$\\
Scherk, Fig.~\ref{fig:joint} & spectral (\ref{app:spectral}) & $\Delta \hat x=0.078$, DOP853 tol.\ $10^{-11}$ & $|\hat x|<40$, periodic; $\hat t_0=-6\ldots-14$\\
Checkerboard, mode, Fig.~\ref{fig:growth}(a) & leapfrog (\ref{app:fd}) & $\Delta x=1/20\ldots1/160$, $\Delta t=\Delta x/4$ (CFL $0.61$) & $[0,8)$, periodic; Bloch mode, $t\le12$\\
Checkerboard, pulse, Fig.~\ref{fig:growth}(a) & leapfrog (\ref{app:fd}) & $\Delta x=1/100$, $1/200$, $\Delta t=\Delta x/4$ (CFL $0.61$) & $|x|<30$, periodic; $t\le12$\\
Graded, mode and pulse, Fig.~\ref{fig:growth}(b) & leapfrog (\ref{app:fd}) & $\Delta x=2\pi/32\ldots2\pi/256$, $\Delta t=\Delta x/2$ (CFL $0.82$); pulse $\Delta x=2\pi/64$, $\Delta t=\Delta x/4$ (CFL $0.5$) & 16 periods, periodic; $|x|<26\pi$, $t\le12\pi$\\
Bendings, Figs.~\ref{fig:checker}(c,d) and~\ref{fig:graded}(b,c) & leapfrog (\ref{app:fd}) & $\Delta x=0.015$ and $1/30$ (CFL $0.4$) & $-49<x<47$ and $|x|<70$, periodic; $t\le12$ and $t\le12\pi$\\
Checkerboard bands, Fig.~\ref{fig:bands}(a,c) & layer matrices (\ref{app:floquet}) & scan step $5\times10^{-4}$, Brent tol.\ $10^{-14}$ & $0<\Lambda<60$, $150$, $400$\\
Graded bands, Fig.~\ref{fig:bands}(b) & DOP853 (\ref{app:floquet}) & tol.\ $10^{-11}$, scan steps $0.002$ and $2.5\times10^{-5}$, Brent tol.\ $10^{-14}$ & $0<\Lambda<3$ and $0.27<\Lambda<0.32$\\
Travelling, Fig.~\ref{fig:travel}(b) & charac\-teristics (\ref{app:char}) & $\Delta s=0.004$, $0.002$, $0.001$; norms on $250$ to $1000$ points per layer & the line; interfaces $\xi=-160,\ldots,38$ for $V=\frac12$ and $-301,\ldots,3$ for $V=1.3$; $t\le60$\\
\bottomrule
\end{tabular}
\end{table}

\subsection{Finite differences}\label{app:fd}
The Scherk material of Figure~\ref{fig:scherk} and the checkerboards of Section~\ref{sec:checker} (Figures~\ref{fig:checker}, \ref{fig:growth} and~\ref{fig:graded}) are computed with the flux-conservative leapfrog scheme
\[
\beta^{n+1/2}_j\big(u^{n+1}_j-u^n_j\big)-\beta^{n-1/2}_j\big(u^n_j-u^{n-1}_j\big)=\frac{\Delta t^2}{\Delta x^2}\Big[\alpha^n_{j+1/2}\big(u^n_{j+1}-u^n_j\big)-\alpha^n_{j-1/2}\big(u^n_j-u^n_{j-1}\big)\Big],
\]
with $\alpha$ on cell faces at integer time levels and $\beta$ at the nodes at half levels. A temporal jump of $\beta$ between two levels then conserves $\beta u_t$ exactly, and a spatial jump of $\alpha$ on a face conserves $\alpha u_x$. Spatial jumps of $\beta$ are placed midway between nodes, and at a time level carrying a temporal jump of $\alpha$, $\alpha^n$ is the average of $\alpha$ over $[t_n-\Delta t/2,t_n+\Delta t/2]$. The first step is $u^1=u^0+\Delta t\,v^0+\frac12\Delta t^2\,\beta^{-1}D(\alpha Du^0)$, and velocities are $(u^{n+1}-u^{n-1})/(2\Delta t)$. The scheme is second order, which we verified against exact solutions with and without interfaces.

The checkerboard with $\alpha_m,\beta_j\in\{1,3\}$ (Figures~\ref{fig:checker}(c) and~\ref{fig:growth}(a)) requires care. Its spatial and temporal bands coincide, so that it lies on the border between growth and no growth (Proposition~\ref{prop:criterion}). The scheme treats $x$ and $t$ slightly differently, and at large $\Lambda$ its discrete spatial pass bands meet its discrete temporal gaps. This produces a spurious exponential growth, at wavenumbers that increase as the grid is refined, which appears after $t\approx16$ on our grids. The results reported for this case stop at $t=12$, where there is convergence.

\subsection{Spectral method}\label{app:spectral}
The joint barrier of Figure~\ref{fig:joint} is computed from the Scherk equation \eqref{eq:scherk_v} in the variables $(\hat x,\hat t)$, with Fourier collocation in $\hat x$ and, in $\hat t$, the explicit Runge--Kutta method of order 8 of Dormand and Prince with adaptive step (DOP853) \cite{Hairer1993}. The coefficients of \eqref{eq:scherk_v} are smooth, so that a spectral method converges much faster than the leapfrog scheme. The data are those of $W=\Phi(\hat x-\hat t)$ at $\hat t=\hat t_0$. In $(x,t)$ they read
\begin{equation}\label{eq:scherk_data}
\zd(x,t_0)=A_0(x)\,\Phi(s(x)),\qquad
\zd_t(x,t_0)=A_0(x)\cosh \hat t_0\Big[-\Phi'(s(x))-\tfrac12\tanh \hat t_0\,\Phi(s(x))\Big],
\end{equation}
with $s(x)=\arsinh(\tan x)-\hat t_0$, $A_0(x)=\sqrt{\cos x\,\cos t_0}$ and $t_0=\arctan(\sinh\hat t_0)$. For $\hat t_0=-6$, $t_0=-1.565839$ and the stiffness is $\alpha(t_0)=\cosh^26=4.1\times10^4$. It grows quickly as $t_0$ approaches $-\pi/2$, and reaches $\cosh^214\approx3.6\times10^{11}$ for $\hat t_0=-14$. Data given at a finite $\hat t_0$ miss the part of the temporal barrier before $\hat t_0$, of size $e^{2\hat t_0}$, so that an even pulse produces a small backward pulse. For $\Phi(z)=\exp(-z^2/2)$ its amplitude is $8.6\times10^{-5}$, $2.1\times10^{-6}$, $5.0\times10^{-8}$, $1.1\times10^{-9}$ and $2.1\times10^{-11}$ for $\hat t_0=-6$, $-8$, $-10$, $-12$ and $-14$.

\subsection{Characteristics}\label{app:char}
The travelling laminate of Figure~\ref{fig:travel}(b), which has $w\neq0$, is computed in the moving frame \eqref{eq:moving_frame} by characteristics. The vector $\mathbf v=(u_\xi,u_s)$ is continuous across the interfaces, because $u$ and the flux $(1-V^2)u_\xi+Vu_s$ are. In layer $j$ it satisfies a system with constant coefficients, whose two invariants are constant along the lines $\dd\xi/\dd s=(-V\pm\gamma_j)/\beta_j$. The value of $\mathbf v$ on an interface at time $s$ is therefore fixed by the two invariants that reach it from the adjacent layers, and each of them is read on the opposite interface at an earlier time, or on the data at $s=0$. The unknowns are the histories of $\mathbf v$ on the interfaces, stored with a step $\Delta s$, and the only approximation is their cubic interpolation in $s$. With the three steps of Table~\ref{tab:numerics}, the norms at $t=60$ are $2.5313$, $2.5314$, $2.5314$ for $V=\frac12$ and $2859.5$, $2860.3$, $2860.4$ for $V=1.3$.

\subsection{Floquet multipliers and dispersion relations}\label{app:floquet}
The band diagrams of Figure~\ref{fig:bands} require the monodromy matrices $M_x(\Lambda)$ and $M_t(\Lambda)$ of \eqref{eq:hill}. For the checkerboard \eqref{eq:checker} they are products of the explicit matrices of the homogeneous layers. For the graded checkerboard \eqref{eq:graded}, whose equations are Mathieu equations, they are computed with DOP853. Band edges are found with Brent's method \cite{Brent1973}. The growth per period $g$ is scanned in $\Lambda$, and for the checkerboard its maxima are refined with Brent's bounded maximization \cite{Brent1973}. The roots of the dispersion relation \eqref{eq:lam_disp} of the travelling laminate are computed with Newton's method, to a residual below $10^{-14}$.

\FloatBarrier

\section*{Data availability}
Data will be made available on request.

\section*{Declaration of generative AI and AI-assisted technologies in the manuscript preparation process}
During the preparation of this work, the author used Claude (Anthropic) to assist with editing the text and preparing the figures. The author reviewed the content and takes full responsibility for the content of the published article.

\end{document}